\documentclass[prd,aps,reprint,preprintnumbers, showpacs, nofootinbib,superscriptaddress,notitlepage]{revtex4-2}
\usepackage{slashed}

\usepackage{subfigure}
\usepackage{empheq}
\usepackage{color}
\usepackage{xcolor}
\usepackage{epsfig}
\usepackage{bbold}
\usepackage{hyperref}

\usepackage{caption}
\usepackage{amssymb,amsthm,amsmath}
\usepackage{textcomp}
\usepackage{verbatim}
\usepackage{listings}
\lstdefinestyle{craftslisting}{
  basicstyle=\small\ttfamily,columns=fullflexible,keepspaces=true,
  showstringspaces=false,breaklines=true,breakatwhitespace=false,
  frame=single,framerule=.35pt,rulecolor=\color{black!38},
  backgroundcolor=\color{black!3},framesep=4pt,
  xleftmargin=.65em,xrightmargin=.65em,aboveskip=6pt,belowskip=6pt
}
\lstdefinestyle{craftsdialogue}{
  style=craftslisting,basicstyle=\small\ttfamily,mathescape=false,texcl=false,
  frame=l,framesep=6pt,framerule=.7pt,rulecolor=\color{black!43},
  backgroundcolor=\color{white},xleftmargin=.85em,xrightmargin=.35em,
  breakindent=1.5em,aboveskip=4pt,belowskip=5pt
}
\usepackage[normalem]{ulem}
\usepackage{rotating}   

\newcommand{\St}{\mathcal{S}}
\newcommand{\Bc}{\mathbf{B}_c}
\newcommand{\Bb}{\mathbf{B}_b}
\newcommand{\Bn}{\mathbf{B}_n}
\DeclareRobustCommand{\CRAFTS}{%
	\mbox{C\kern-.045em R\kern-.15em
		\raisebox{.56ex}[0pt][0pt]{\scalebox{.76}{A}}\kern-.075em
		F\kern-.065em\raisebox{-.46ex}[0pt][0pt]{T}\kern-.045em S}%
}

\usepackage[compat=1.1.0]{tikz-feynman}
\usetikzlibrary{positioning,decorations.pathmorphing,decorations.pathreplacing,decorations.markings,calc,arrows.meta}
\usepackage{pgfplots}
\pgfplotsset{compat=1.18}
\tikzfeynmanset{warn luatex=false,arrow size=1.0pt}
\tikzfeynmanset{arrow size=1.0pt}
\tikzset{
  tdaLine/.style={thin,-{Stealth[length=1.7pt]}},
  tdaAntiLine/.style={thin,-{Stealth[length=1.7pt]}},
  tdaBracket/.style={thin,black},
  tdaSymBrace/.style={thin,decorate,decoration={brace,amplitude=5.0pt},black},
  tdaSelfLoop/.style={thin,black},
  tdaLabel/.style={font=\footnotesize},
  tdaParticle/.style={font=\footnotesize\bfseries},
  tdaTopo/.style={font=\small\itshape},
}
\hypersetup{hidelinks,pdfauthor={Chao-Qiang Geng, Chia-Wei Liu, Sheng-Lin Liu},pdftitle={\CRAFTS{}: Contraction of Representations and Amplitude Fitting Toolkit of SU(3)\_F}}

\begin{document}

\title{\CRAFTS{}: Contraction of Representations and Amplitude Fitting Toolkit of \texorpdfstring{$SU(3)_F$}{SU(3)\_F}}

\author{Chao-Qiang Geng}\email{cqgeng@ucas.ac.cn}
\affiliation{School of Fundamental Physics and Mathematical Sciences, Hangzhou Institute for Advanced Study, UCAS, Hangzhou 310024, China}

\author{Chia-Wei Liu}\email{chiaweiliu@ucas.ac.cn}
\affiliation{School of Fundamental Physics and Mathematical Sciences, Hangzhou Institute for Advanced Study, UCAS, Hangzhou 310024, China}

\author{Sheng-Lin Liu}\email{liushenglin22@mails.ucas.ac.cn}
\affiliation{School of Fundamental Physics and Mathematical Sciences, Hangzhou Institute for Advanced Study, UCAS, Hangzhou 310024, China}
\affiliation{Institute of Theoretical Physics, UCAS, Beijing 100190, China}
\affiliation{University of Chinese Academy of Sciences, 100190 Beijing, China}

\begin{abstract}
\CRAFTS{} is a skill for language-model agents studying nonleptonic decays of charm and bottom hadrons using light-flavor $SU(3)_F$ symmetry. Starting from the four-quark weak Hamiltonian, it constructs equivalent irreducible representation and topological diagram descriptions of the decay amplitudes and incorporates first-order flavor breaking, neutral meson mixing and particle exchange. The skill reproduces published amplitude spaces and observables using the conventions and inputs of the original analyses. By fitting common reduced amplitudes to measurements in its experimental database, the skill can predict branching fractions and polarization observables in related channels under the chosen assumptions. \CRAFTS{} also supports complete amplitude analyses independently of a fit, deriving relations among channels and determining the observable consequences of physical assumptions. In the benchmarks, each of the two language-model agents passed all four trials with \CRAFTS{} and none of its forty unaided trials. Future joint fits to interfering resonant amplitudes on the Dalitz plot could determine their relative phases and extend the analysis to direct charge--parity (CP) asymmetries.
\end{abstract}
\maketitle

\section{Introduction}
\label{sec:intro}

Exclusive nonleptonic charm and bottom decays depend on hadronic matrix elements that are difficult to calculate individually. In the $SU(3)_F$ limit $m_u=m_d=m_s$, the Wigner--Eckart theorem expresses the amplitudes for fixed initial and final multiplets as known linear combinations of the same reduced matrix elements of the weak Hamiltonian~\cite{deSwart:1963pdg,Zeppenfeld:1980ex,Savage:1989qr}. Fits within $SU(3)_F$ flavor symmetry to measured channels can therefore predict rates and polarizations in other channels without assuming factorization or specifying a quark model for the hadronic matrix elements~\cite{Gronau:1994rj,Cheng:2019ggx,Cheng:2024hdo,Bhattacharya:2025wcq}. A 2010 $SU(3)_F$ fit to Cabibbo-favored charm decays predicted the branching fraction $\mathcal{B}(D^+\to K^+\eta)=(0.98\pm0.04)\times10^{-4}$~\cite{Cheng:2010ry}. Belle first observed this decay in 2011 and measured $(1.08\pm0.17\pm0.08)\times10^{-4}$, in agreement with the prediction~\cite{Belle:2011tmj}. A 2015 $SU(3)_F$ fit to charmless $B$ decays into two pseudoscalars predicted $\mathcal{B}(B_s^0\to K^0\bar K^0)=(18.50\pm2.68)\times10^{-6}$~\cite{Cheng:2014rfa}. Belle's first observation in 2016 gave $(19.6^{+5.8}_{-5.1}\pm1.0\pm2.0)\times10^{-6}$, again consistent with the prediction~\cite{Belle:2015gho}.

An incomplete amplitude basis can impose spurious relations among channels. Earlier topological diagram analyses of charmless $B$ decays to two pseudoscalars omitted independent amplitudes. Restoring them made the diagrammatic and irreducible $SU(3)_F$ decompositions equivalent~\cite{He:2018php,He:2018joe}. Each choice of external multiplets and final-state multiplicity requires a new set of contractions, the removal of linear dependencies and the evaluation of the surviving tensors in every channel~\cite{Geng:2018upx,Geng:2019xbo,Geng:2019awr,Cen:2019ims,Roy:2020nyx,Geng:2020zgr,Zhong:2024qqs,Geng:2024sgq,Wang:2025bdl,Yang:2025orn,Wu:2026cyf}. First-order $SU(3)_F$ flavor breaking introduces additional contractions~\cite{Yang:2025orn,Muller:2015lua,Geng:2025wfi}. We developed \CRAFTS{} so that a language-model agent can carry out these calculations with symbolic algebra, match the quark-flow diagrams to the independent flavor tensors and fit the resulting amplitudes to measured branching fractions and polarizations. Across four benchmark decay modes, GPT-6.2-Sol and DeepSeek-V4.1-Flash each passed $4/4$ trials with \CRAFTS{} and $0/40$ unaided trials.

Irreducible representation amplitudes (IRA) organize the independent matrix elements by flavor, while topological diagram amplitudes (TDA) identify the quark lines on which a color constraint acts~\cite{He:2018php,He:2018joe,Zhong:2024qqs,Chau:1987tk,Chau:1995gk,Wang:2024ztg}. Without a representation subscript, $\Bc$ and $\Bb$ denote the charm and bottom baryon antitriplets, respectively. We denote the light baryon octet by $\Bn$ and the decuplet by $\mathbf{B}_D$. The fields $P$, $V$ and $S$ denote the light pseudoscalar, vector and scalar nonets, respectively. Section~\ref{sec:theory} develops the two descriptions from the four-quark weak Hamiltonian through first order in flavor breaking and relates the amplitudes to decay observables. Section~\ref{sec:crafts} describes the modules that implement this framework and explains how the fit uses measurements from the decay database or from the user to constrain predictions. Section~\ref{sec:tests} compares the calculated amplitudes and observables with their published counterparts and reports the benchmark tests. Appendix~\ref{app:worked} follows the $\Bc\to\Bn PP$ calculation from the initial request to the fit and its illustrative predictions at the selected minimum. Appendix~\ref{app:scalar-structure} illustrates an analysis independent of a fit by determining what flavor data can resolve about the constituents of scalar mesons.

\section{Flavor amplitudes and decay observables}
\label{sec:theory}

The parent contains an active charm or bottom quark and the final hadrons contain light quarks and antiquarks. The charm mesons $D$ and bottom mesons $\overline B$ form antitriplets, and the heavy baryons form antitriplets or sextets. The light-quark and antiquark fields are $q^i$ and $\bar q_i$, with $i=1,2,3$ corresponding to $u,d,s$, respectively. In the standard irreducible tensor basis the upper indices and the lower indices are separately symmetric, and all upper--lower traces vanish. The outgoing particles enter through dual tensors~\cite{deSwart:1963pdg,Savage:1989qr,He:2018joe}. A pseudoscalar or vector nonet also retains its independent singlet trace. For either the lighter or heavier nonet of light-flavor scalar mesons, a quark--antiquark pair and a flavor-antisymmetric diquark--antidiquark pair both realize $\mathbf{8}\oplus\mathbf{1}$~\cite{Jaffe:1976ig,Maiani:2004uc,Cheng:2010vk}. Their valence assignments specify different quark contractions.

The local four-quark basis of the Standard Model weak Hamiltonian contains two current--current operators, four quantum chromodynamics (QCD) penguin operators and four electroweak penguin operators~\cite{Buchalla:1995vs,Beneke:2001ev}. The left- and right-handed currents are $(\bar q_i q^j)_{L,R}=\bar q_i\gamma_{\kappa}(1\mp\gamma_5)q^j$, with the Lorentz index $\kappa$ contracted between currents. The color indices are sans-serif $\mathsf{a},\mathsf{b}$. For $c\to q^i q^j\bar q_k$, the two current--current operators are

\begin{equation}
\begin{aligned}
 (Q_1^c)_{ij}{}^k&=(\bar q_{i\mathsf{a}}c_{\mathsf{b}})_L(\bar q_{j\mathsf{b}}q^k_{\mathsf{a}})_L,\\
 (Q_2^c)_{ij}{}^k&=(\bar q_{i\mathsf{a}}c_{\mathsf{a}})_L(\bar q_{j\mathsf{b}}q^k_{\mathsf{b}})_L.
\end{aligned}
\label{eq:tree-basis}
\end{equation}

In the penguin operators, $\ell$ runs over the active flavors at the renormalization scale $\mu$ and $e_{\ell}$ is the charge of $q^{\ell}$ in units of the positron charge. The two chiralities in each row follow the order of the operator numbers.

\begin{equation}
\begin{aligned}
 (Q_{3,5}^c)_i&=(\bar q_{i\mathsf{a}}c_{\mathsf{a}})_L
              \sum_{\ell}(\bar q_{\ell\mathsf{b}}q^{\ell}_{\mathsf{b}})_{L,R},\\
 (Q_{4,6}^c)_i&=(\bar q_{i\mathsf{a}}c_{\mathsf{b}})_L
              \sum_{\ell}(\bar q_{\ell\mathsf{b}}q^{\ell}_{\mathsf{a}})_{L,R},\\
 (Q_{7,9}^c)_i&=\tfrac32(\bar q_{i\mathsf{a}}c_{\mathsf{a}})_L
              \sum_{\ell} e_{\ell}(\bar q_{\ell\mathsf{b}}q^{\ell}_{\mathsf{b}})_{R,L},\\
 (Q_{8,10}^c)_i&=\tfrac32(\bar q_{i\mathsf{a}}c_{\mathsf{b}})_L
              \sum_{\ell} e_{\ell}(\bar q_{\ell\mathsf{b}}q^{\ell}_{\mathsf{a}})_{R,L}.
\end{aligned}
\label{eq:penguin-basis}
\end{equation}

The bottom operators $Q_n^b$ follow from Eqs.~\eqref{eq:tree-basis} and \eqref{eq:penguin-basis} by replacing the decaying $c$ field with $b$. An explicit heavy-flavor component, such as $q^c=c$ or $q^b=b$, is a singlet under $SU(3)_F$. In the light-flavor sum the QCD current is a singlet, while the electroweak current carries the charge matrix $\operatorname{diag}(2/3,-1/3,-1/3)$ in the $u,d,s$ basis. Each active heavy-quark pair gives a separate singlet contraction.

Let $G_F$ be the Fermi constant and $C_n(\mu)$ the Wilson coefficient of $Q_n$ at scale $\mu$ in the chosen scheme. The Cabibbo--Kobayashi--Maskawa (CKM) matrix element $V_{ij}$ couples up-type flavor $i$ to down-type flavor $j$~\cite{Cabibbo:1963yz,Kobayashi:1973fv}. In these conventions the charm and bottom Hamiltonians are

\begin{align}
\mathcal{H}_{\mathrm{eff}}^{\Delta C=1}
&={G_F\over\sqrt2}\Bigg[
 \sum_{i,k=d,s} V_{ci}^{*}V_{uk}
       \sum_{n=1}^{2}C_n (Q_n^c)_{iu}{}^k \nonumber\\
 &\quad{}- V_{cb}^{*}V_{ub}\sum_{n=3}^{10}C_n(Q_n^c)_u
 \Bigg]+\mathrm{h.c.} \label{eq:h-charm} \\
\mathcal{H}_{\mathrm{eff}}^{\Delta B=1}
&={G_F\over\sqrt2}\sum_{j=d,s}\Bigg[
 \sum_{i,k=u,c}V_{ib}V_{kj}^{*}
       \sum_{n=1}^{2}C_n (Q_n^b)_{ij}{}^k \nonumber\\
 &\quad{}-V_{tb}V_{tj}^{*}\sum_{n=3}^{10}C_n(Q_n^b)_j
 \Bigg]+\mathrm{h.c.} \label{eq:h-bottom}
\end{align}

Here $\Delta C$ and $\Delta B$ denote changes in charm and beauty, and h.c.\ denotes the Hermitian conjugate. In Eq.~\eqref{eq:h-charm} the penguin term carries $-\lambda_b^{(c)}$, with $\lambda_b^{(c)}=V_{cb}^*V_{ub}$. We write $\lambda_{sd}^{(c)}=(V_{cs}^*V_{us}-V_{cd}^*V_{ud})/2$ for half the difference of the two diagonal tree factors. The off-diagonal charm currents give the Cabibbo-favored and doubly Cabibbo-suppressed transitions. In Eq.~\eqref{eq:h-bottom}, terms with $i\ne k$ carry net charm and have zero matrix element for the stated light final states. For each pair of operators the color-definite combinations are
\begin{equation}
\begin{aligned}
&O_\pm^{(n)}=\tfrac12\bigl(Q_{2n}\pm Q_{2n-1}\bigr),\\
&C_\pm^{(n)}(\mu)=C_{2n}(\mu)\pm C_{2n-1}(\mu),\quad n=1,\ldots,5.
\end{aligned}
\label{eq:color}
\end{equation}
Here $O_+^{(n)}$ and $O_-^{(n)}$ are respectively symmetric and antisymmetric in the color assignment of the two produced quarks, and $C_\pm^{(n)}$ are their Wilson coefficients. When both produced quarks are light, the Fierz identity for currents of the same chirality selects the corresponding exchange symmetry of their flavor indices. In the ordered flavor tensor $H^{ij}{}_{k}$ the upper indices label the two quarks and the lower index the antiquark. Its irreducible content is a symmetric traceless $\mathbf{15}$, an antisymmetric traceless $\overline{\mathbf{6}}$ and two triplet traces. Each source selects a definite combination of the traces and retains its CKM and Wilson factors~\cite{He:2018joe,Yang:2025orn,Buchalla:1995vs}.

For each weak representation the number of reduced matrix elements is the singlet multiplicity in the tensor product of the parent and weak-operator representations with the dual representations of the outgoing hadrons. The Littlewood--Richardson rule gives this multiplicity independently of a tensor basis~\cite{Littlewood:1934}. Contracting the indices with Kronecker and Levi-Civita tensors and imposing the three-dimensional tensor identities gives the IRA basis. A single insertion of the light-quark mass octet, represented by the spurion $\hat M$, generates the first-order effects of $SU(3)_F$ breaking in the decay amplitude. In the isospin limit $m_u=m_d$, we use the normalized octet direction $\hat M=\operatorname{diag}(1,1,-2)/\sqrt6$ in the $(u,d,s)$ basis and absorb its coefficient, proportional to the strange--light quark mass difference $m_s-m_u$, into the first-order reduced matrix elements~\cite{Yang:2025orn,Grossman:2012ry,Hiller:2012xm}. Flavor traces of nonet fields and distinct embeddings of a repeated weak representation carry independent coefficients.

The complementary Wick construction connects every valence field and weak-operator endpoint at the minimum order of color-singlet pair creation required by each routing. Light lines may propagate as spectators, annihilate at a current or form loops. An internal quark line can join the two weak currents or close on a single current. Each routing retains the weak factor of its parent operator. In the TDA the same first-order $SU(3)_F$-breaking correction is obtained by inserting $\hat M$ on one allowed light-quark line at a time~\cite{He:2018php,Muller:2015lua,Chau:1987tk,Chau:1995gk}. A tensor orientation is an ordered assignment of quark lines to hadron indices. One quark-flow diagram can have several independent tensor orientations. Let $F_{\mathrm{IRA}}$ and $F_{\mathrm{TDA}}$ collect the two sets of tensors as columns, evaluated on the same external components with the same index conventions. For each weak source, representation embedding and order in flavor breaking, the IRA and TDA span the same amplitude space precisely when
\begin{equation}
\operatorname{rank}F_{\mathrm{IRA}}=\operatorname{rank}F_{\mathrm{TDA}}
 =\operatorname{rank}\!\begin{pmatrix}F_{\mathrm{IRA}}&F_{\mathrm{TDA}}\end{pmatrix}.
\label{eq:rank}
\end{equation}
The last matrix in Eq.~\eqref{eq:rank} contains the columns of both constructions. The common rank is the number of independent amplitudes, and the two bases are related by an invertible change of coordinates. This change of basis carries restrictions on quark flow into the invariant-tensor description. In IRA coordinates each left null vector of the surviving TDA columns gives a linear constraint on the allowed amplitude~\cite{He:2018php,He:2018joe,Zhong:2024qqs}.

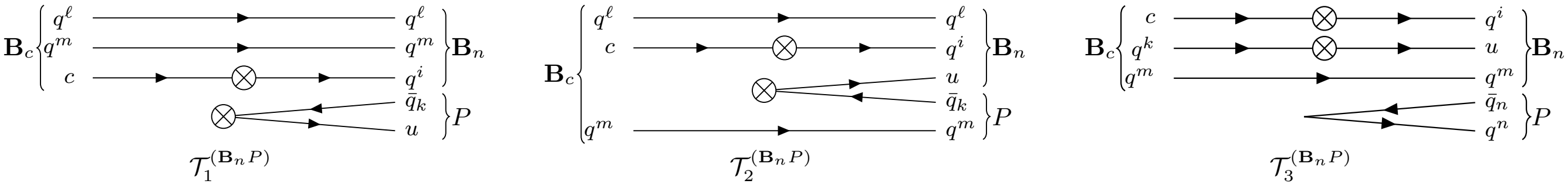
\begin{figure*}[!tp]
\centering
\begin{minipage}[b]{.32\linewidth}\centering
\resizebox{\linewidth}{!}{%
\begin{tikzpicture}[x=1cm,y=1cm,scale=1.00,transform shape]
\begin{scope}[shift={(0.00,0.00)}]
\begin{feynman}
\coordinate (pU8r0) at (4.04,0.15);
\node[tdaLabel,anchor=west] at (4.05,0.15) {$ \bar q_{k} $};
\coordinate (pU8r1) at (4.04,0.46);
\node[tdaLabel,anchor=west] at (4.05,0.46) {$ q^{i} $};
\coordinate (pU8l1) at (0.20,0.46);
\node[tdaLabel,anchor=east] at (0.08,0.46) {$ c $};
\vertex[crossed dot] (pU8m1) at (2.12,0.46) {};
\coordinate (pU8r2) at (4.04,-0.21);
\node[tdaLabel,anchor=west] at (4.05,-0.21) {$ u $};
\coordinate (pU8r3) at (4.04,1.22);
\node[tdaLabel,anchor=west] at (4.05,1.22) {$ q^{\ell} $};
\coordinate (pU8l3) at (0.20,1.22);
\node[tdaLabel,anchor=east] at (0.08,1.22) {$ q^{\ell} $};
\coordinate (pU8r4) at (4.04,0.84);
\node[tdaLabel,anchor=west] at (4.05,0.84) {$ q^{m} $};
\coordinate (pU8l4) at (0.20,0.84);
\node[tdaLabel,anchor=east] at (0.08,0.84) {$ q^{m} $};
\vertex[crossed dot] (pU8weakcurrent2) at (1.86,-0.03) {};
\diagram* {
    (pU8l1) -- [fermion] (pU8m1) -- [fermion] (pU8r1),
    (pU8l3) -- [fermion] (pU8r3),
    (pU8l4) -- [fermion] (pU8r4),
    (pU8r0) -- [fermion] (pU8weakcurrent2),
    (pU8weakcurrent2) -- [fermion] (pU8r2)
};
\draw [decoration={brace}, decorate] (-0.42,0.30) -- (-0.42,1.38) node [pos=0.5,left] {$ \Bc $};
\draw [decoration={brace}, decorate] (4.64,1.33) -- (4.64,0.35) node [pos=0.5,right] {$ \Bn $};
\draw [decoration={brace}, decorate] (4.64,0.26) -- (4.64,-0.32) node [pos=0.5,right] {$ P $};
\node[tdaTopo] at (1.95,-0.65) {$ \mathcal{T}_{1}^{(\Bn P)} $};
\end{feynman}
\end{scope}
\end{tikzpicture}
}\end{minipage}
\hfill
\begin{minipage}[b]{.32\linewidth}\centering
\resizebox{\linewidth}{!}{%
\begin{tikzpicture}[x=1cm,y=1cm,scale=1.00,transform shape]
\begin{scope}[shift={(0.00,0.00)}]
\begin{feynman}
\coordinate (pU7r0) at (4.04,0.15);
\node[tdaLabel,anchor=west] at (4.05,0.15) {$ \bar q_{k} $};
\coordinate (pU7r1) at (4.04,0.84);
\node[tdaLabel,anchor=west] at (4.05,0.84) {$ q^{i} $};
\coordinate (pU7l1) at (0.20,0.84);
\node[tdaLabel,anchor=east] at (0.08,0.84) {$ c $};
\vertex[crossed dot] (pU7m1) at (2.12,0.84) {};
\coordinate (pU7r2) at (4.04,0.46);
\node[tdaLabel,anchor=west] at (4.05,0.46) {$ u $};
\coordinate (pU7r3) at (4.04,1.22);
\node[tdaLabel,anchor=west] at (4.05,1.22) {$ q^{\ell} $};
\coordinate (pU7l3) at (0.20,1.22);
\node[tdaLabel,anchor=east] at (0.08,1.22) {$ q^{\ell} $};
\coordinate (pU7r4) at (4.04,-0.21);
\node[tdaLabel,anchor=west] at (4.05,-0.21) {$ q^{m} $};
\coordinate (pU7l4) at (0.20,-0.21);
\node[tdaLabel,anchor=east] at (0.08,-0.21) {$ q^{m} $};
\vertex[crossed dot] (pU7weakcurrent2) at (1.86,0.30) {};
\diagram* {
    (pU7l1) -- [fermion] (pU7m1) -- [fermion] (pU7r1),
    (pU7l3) -- [fermion] (pU7r3),
    (pU7l4) -- [fermion] (pU7r4),
    (pU7r0) -- [fermion] (pU7weakcurrent2),
    (pU7weakcurrent2) -- [fermion] (pU7r2)
};
\draw [decoration={brace}, decorate] (-0.42,-0.37) -- (-0.42,1.38) node [pos=0.5,left] {$ \Bc $};
\draw [decoration={brace}, decorate] (4.64,1.33) -- (4.64,0.35) node [pos=0.5,right] {$ \Bn $};
\draw [decoration={brace}, decorate] (4.64,0.26) -- (4.64,-0.32) node [pos=0.5,right] {$ P $};
\node[tdaTopo] at (1.95,-0.65) {$ \mathcal{T}_{2}^{(\Bn P)} $};
\end{feynman}
\end{scope}
\end{tikzpicture}
}\end{minipage}
\hfill
\begin{minipage}[b]{.32\linewidth}\centering
\resizebox{\linewidth}{!}{%
\begin{tikzpicture}[x=1cm,y=1cm,scale=0.84,transform shape]
\begin{scope}[shift={(0.00,0.00)}]
\begin{feynman}
\coordinate (pU10r0) at (4.04,-0.21);
\node[tdaLabel,anchor=west] at (4.05,-0.21) {$ q^{n} $};
\coordinate (pU10r1) at (4.04,0.15);
\node[tdaLabel,anchor=west] at (4.05,0.15) {$ \bar q_{n} $};
\coordinate (pU10r2) at (4.04,1.22);
\node[tdaLabel,anchor=west] at (4.05,1.22) {$ q^{i} $};
\coordinate (pU10l2) at (0.20,1.22);
\node[tdaLabel,anchor=east] at (0.08,1.22) {$ c $};
\vertex[crossed dot] (pU10m2) at (2.12,1.22) {};
\coordinate (pU10r3) at (4.04,0.84);
\node[tdaLabel,anchor=west] at (4.05,0.84) {$ u $};
\coordinate (pU10l3) at (0.20,0.84);
\node[tdaLabel,anchor=east] at (0.08,0.84) {$ q^{k} $};
\vertex[crossed dot] (pU10m3) at (2.12,0.84) {};
\coordinate (pU10r4) at (4.04,0.46);
\node[tdaLabel,anchor=west] at (4.05,0.46) {$ q^{m} $};
\coordinate (pU10l4) at (0.20,0.46);
\node[tdaLabel,anchor=east] at (0.08,0.46) {$ q^{m} $};
\coordinate (pU10vacuumpair1) at (1.86,-0.03);
\diagram* {
    (pU10l2) -- [fermion] (pU10m2) -- [fermion] (pU10r2),
    (pU10l3) -- [fermion] (pU10m3) -- [fermion] (pU10r3),
    (pU10l4) -- [fermion] (pU10r4),
    (pU10vacuumpair1) -- [fermion] (pU10r0),
    (pU10r1) -- [fermion] (pU10vacuumpair1)
};
\draw [decoration={brace}, decorate] (-0.42,0.30) -- (-0.42,1.38) node [pos=0.5,left] {$ \Bc $};
\draw [decoration={brace}, decorate] (4.64,1.33) -- (4.64,0.35) node [pos=0.5,right] {$ \Bn $};
\draw [decoration={brace}, decorate] (4.64,0.26) -- (4.64,-0.32) node [pos=0.5,right] {$ P $};
\node[tdaTopo] at (1.95,-0.65) {$ \mathcal{T}_{3}^{(\Bn P)} $};
\end{feynman}
\end{scope}
\end{tikzpicture}
}\end{minipage}
\caption{Three tree routings for $\Bc\to\Bn P$. The crossed dots mark the weak currents for $c\to q^i u\bar q_k$, with $i,k\in\{d,s\}$. In $\mathcal{T}_1^{(\Bn P)}$ the weak quarks enter different hadrons. Both enter the final baryon in $\mathcal{T}_2^{(\Bn P)}$. In $\mathcal{T}_3^{(\Bn P)}$ an initial light quark enters the weak interaction with the charm quark, and the vacuum pair $q^n\bar q_n$ forms the meson. The color-symmetric $O_+^{(1)}$ survives in $\mathcal{T}_1^{(\Bn P)}$. Diagram numbers are assigned separately for each decay mode and valence assignment.}
\label{fig:kpw}
\end{figure*}

The K\"orner--Pati--Woo (KPW) rule acts on a particular quark assignment~\cite{Zhong:2024qqs,Korner:1970xq,Pati:1970fg}. Two quarks from a color-symmetric weak source $O_+^{(n)}$ have zero overlap with the antisymmetric color tensor of one outgoing baryon. The same overlap vanishes when the heavy quark and a light valence quark from one initial baryon enter the two currents. A color-antisymmetric diquark has the corresponding selection rule when both weak quarks enter it. Figure~\ref{fig:kpw} shows that the color-symmetric source contributes to tree diagram $\mathcal{T}_1^{(\Bn P)}$ and vanishes in $\mathcal{T}_2^{(\Bn P)}$, where both weak quarks enter the outgoing baryon. Removing the vanishing orientations and taking the rank of the surviving columns imposes the corresponding constraint on both amplitude bases.

Spin and flavor must also have the required exchange parity. For a permutation $g$ of identical field slots, let $D_{\mathrm{F}}(g)$ act on the flavor tensors and $D_{\mathrm{s}}(g)$ on the spin and momentum basis. With $\mathsf{G}$ the group of slot permutations and $\epsilon(g)$ the Bose or Fermi sign, the exchange projector on the combined flavor and spin--momentum space is proportional to
\begin{equation}
 \sum_{g\in \mathsf{G}}\epsilon(g)\,D_{\mathrm{F}}(g)\otimes D_{\mathrm{s}}(g).
 \label{eq:exchange}
\end{equation}
In Eq.~\eqref{eq:exchange}, permuting entire hadrons transports flavor, momenta and spin axes to a common frame. Exchanges of identical bosons have $\epsilon(g)=+1$. For identical fermions, $\epsilon(g)$ is the parity of the permutation. The symmetry factor in the width counts identical physical particles in the specified charge channel.

For daughters with spins $\mathsf{s}_1,\mathsf{s}_2$, their total spin $\mathsf{s}$ couples to the relative orbital angular momentum $L$ to give the parent spin $J$. The weak decay admits both even and odd $L$ when they satisfy the triangle rules. If $h_1,h_2$ are the daughter helicities along their own momenta, the aligned helicity amplitude in channel $f$ is~\cite{Jacob:1959at}
\begin{equation}
\begin{aligned}
\mathsf{H}_{h_1h_2}(f)&=
 \sum_{L,\mathsf{s}}\sqrt{\frac{2L+1}{2J+1}}\,
 \langle L\,0,\mathsf{s}\,(h_1-h_2)\mid J\,(h_1-h_2)\rangle
 \\
 &\quad{}\times\langle \mathsf{s}_1h_1,\mathsf{s}_2(-h_2)\mid \mathsf{s}\,(h_1-h_2)\rangle\,
 \mathsf{q}^L\,\widehat{\mathcal{A}}^{\,L\mathsf{s}}(f).
\end{aligned}
\label{eq:ls}
\end{equation}
The brackets denote Condon--Shortley Clebsch--Gordan coefficients. The first daughter defines the positive helicity axis, $\mathsf{q}$ is the daughter momentum magnitude in the parent rest frame, and $\widehat{\mathcal{A}}^{\,L\mathsf{s}}(f)$ is the reduced flavor amplitude with the centrifugal factor $\mathsf{q}^L$ removed. We use the spectroscopic notation ${}^{2\mathsf{s}+1}L_J$. For a spin-one-half parent decaying to a spin-one-half baryon and a pseudoscalar, the allowed waves are ${}^{2}S_{1/2}$ and ${}^{2}P_{1/2}$. With a vector meson there are also ${}^{4}P_{1/2}$ and ${}^{4}D_{1/2}$. With the baryon as daughter 1 in Eq.~\eqref{eq:ls}, the coefficient $\alpha$ of the parent polarization along the baryon momentum and the longitudinal daughter polarization $\mathrm{P}_L$ for an unpolarized parent are~\cite{Geng:2020zgr,Lee:1957qs}
\begin{equation}
\begin{aligned}
\alpha&=\frac{\sum_{h_1,h_2}2(h_1-h_2)|\mathsf{H}_{h_1h_2}|^2}
                   {\sum_{h_1,h_2}|\mathsf{H}_{h_1h_2}|^2},
 \\
 \mathrm{P}_L&=\frac{\sum_{h_1,h_2}2h_1|\mathsf{H}_{h_1h_2}|^2}
                {\sum_{h_1,h_2}|\mathsf{H}_{h_1h_2}|^2}.
\end{aligned}
\label{eq:analyzers}
\end{equation}
For a pseudoscalar $h_2=0$, so $\alpha=\mathrm{P}_L$. A vector meson admits transverse helicities and the two weights in Eq.~\eqref{eq:analyzers} differ. For example, the asymmetry reported for the $\Lambda\rho(770)^+$ component of $\Lambda_c^+\to\Lambda\pi^+\pi^0$ uses the $\mathrm{P}_L$ weights~\cite{BESIII:2022udq}. The helicity definition determines which observable a measured asymmetry constrains.

For a direct multibody decay, spin and orbital angular momenta are coupled along a Jacobi tree~\cite{Jacob:1959at,JPAC:2019ufm}. The multibody fit fixes the internal Jacobi links to relative $S$~waves and takes the reduced amplitudes to be constant over phase space. The last daughter can recoil against the cluster in any partial wave allowed by angular momentum unless it has an identical partner, in which case the fit also fixes that relative motion to an $S$~wave. For instance, in $\Bc\to\Bn PP$ this retains the baryon recoil $S$ and $P$~waves with the two pseudoscalar mesons in an internal $S$~wave~\cite{Geng:2018upx,Cen:2019ims,Geng:2024sgq}. Each additional internal partial wave introduces a separate set of reduced amplitudes to be determined from data.

Physical external states are formed before squaring the amplitudes. For neutral meson daughters, \CRAFTS{} includes $K^0$--$\bar K^0$, $\eta$--$\eta'$ and $\omega$--$\phi$ mixing, as well as isoscalar mixing in each scalar nonet. For example, in $D^0\to K_{S,L}^0\pi^0$ the $K^0\pi^0$ production amplitude enters with weight $1/(2p_K)$ and the $\bar K^0\pi^0$ amplitude with weight $\pm1/(2q_K)$, with mixing coefficients defined by $|K_{S,L}^0\rangle=p_K|K^0\rangle\pm q_K|\bar K^0\rangle$~\cite{Azimov:KaonProduction,Grossman:KaonProduction}. The resulting spin amplitude $\mathcal{M}_f$ in channel $f$ is linear in the column vector $a$ of independent reduced amplitudes, with their Wilson factors and common weak normalization absorbed. In natural units the decay width $\Gamma_f$ and branching fraction $\mathcal{B}_f$ are
\begin{equation}
\begin{aligned}
\Gamma_f &=
 \frac{1}{2m_{\mathrm{in}}\prod_r n_r!}
 \int d\Phi_f\,\text{Tr}[\mathcal{M}_f\,\boldsymbol{\rho}\,\mathcal{M}_f^\dagger]=a^\dagger \mathbf{G}_f a,
 \\
 \mathcal{B}_f&=\tau_{\mathrm{in}}\Gamma_f.
\end{aligned}
\label{eq:width}
\end{equation}
Here $m_{\mathrm{in}}$ and $\tau_{\mathrm{in}}$ are the parent mass and lifetime, $\boldsymbol{\rho}$ is its unit-trace spin density matrix, and $d\Phi_f$ is the Lorentz-invariant phase-space measure for labeled daughters. The trace sums over the final spins, and $n_r$ is the multiplicity of daughter species $r$ in channel $f$. The Hermitian matrix $\mathbf{G}_f$ includes CKM factors, spin sums, centrifugal factors and phase-space integration. An angular or polarization moment inserts its spin operator or angular weight before integration. A measured ratio uses the integrated numerator and denominator. When first-order $SU(3)_F$ breaking is selected, Eq.~\eqref{eq:width} uses the full square of the sum of the symmetry-limit amplitude and its single-insertion correction, with physical masses in the phase-space integral.

\section{Construction of \CRAFTS{} and the experimental database}
\label{sec:crafts}

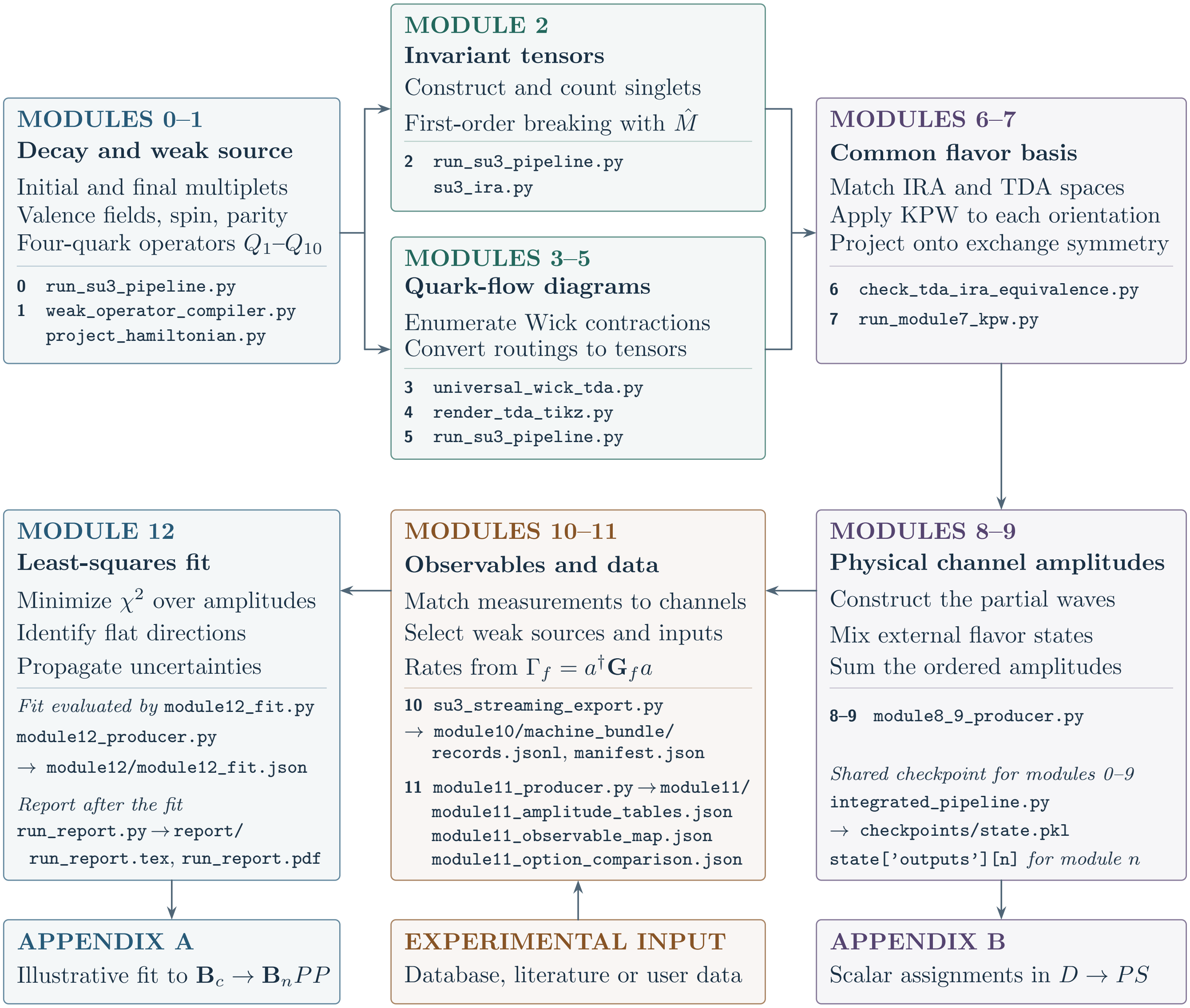
\begin{figure*}[!tp]
\centering
\begingroup
\definecolor{craftsInk}{HTML}{193044}
\definecolor{craftsLine}{HTML}{506677}
\definecolor{craftsBlue}{HTML}{275A78}
\definecolor{craftsGreen}{HTML}{23685D}
\definecolor{craftsPurple}{HTML}{554470}
\definecolor{craftsEarth}{HTML}{875426}
\newcommand{\wfFile}[1]{{\normalfont\ttfamily\upshape\detokenize{#1}}}
\newcommand{\wfScript}[2]{\href{https://github.com/Charmfield/CRAFTS/blob/b064005ec9f521002abdcd4a46f762cec452fb57/crafts/scripts/#1.py\#L#2}{\wfFile{#1.py}}}
\newcommand{\wfStage}[2]{\href{https://github.com/Charmfield/CRAFTS/blob/b064005ec9f521002abdcd4a46f762cec452fb57/crafts/scripts/integrated_pipeline.py\#L#1}{#2}}
\newcommand{\wfNo}[1]{\makebox[1.45em][l]{\normalfont\sffamily\bfseries\fontsize{7.2}{8.4}\selectfont #1}}
\newcommand{\wfArrow}{\ensuremath{\rightarrow}}
\normalfont\normalsize
\begin{tikzpicture}[x=.06075\linewidth,y=1.24cm,
   wfline/.style={draw=craftsLine,line width=.68pt,line cap=round,line join=round},
   wfarrow/.style={wfline,-{Stealth[length=2.0mm,width=1.45mm]}},
   wflabel/.style={anchor=west,inner sep=0pt,outer sep=0pt,font=\normalfont\normalsize\bfseries},
   wftitle/.style={anchor=west,inner sep=0pt,outer sep=0pt,font=\normalfont\normalsize\bfseries,text=craftsInk},
   wfbody/.style={anchor=west,inner sep=0pt,outer sep=0pt,font=\normalfont\normalsize,text=craftsInk},
   wfsmall/.style={anchor=west,inner sep=0pt,outer sep=0pt,font=\normalfont\normalsize,text=craftsInk},
   wfcode/.style={anchor=west,inner sep=0pt,outer sep=0pt,font=\normalfont\fontsize{8.0}{9.4}\selectfont,text=craftsInk},
   wfnote/.style={anchor=west,inner sep=0pt,outer sep=0pt,font=\normalfont\fontsize{8.2}{9.5}\selectfont\itshape,text=craftsInk}]
\path[fill=craftsBlue!5!white,draw=craftsBlue!72!white,line width=.52pt,rounded corners=2.1pt] (0,-0.67) rectangle (4.6,2.52);
\node[wflabel,text=craftsBlue] (inputlabel) at (0.180,2.270) {\wfStage{516}{MODULES 0--1}};
\node[wftitle] (inputtitle) at (0.180,1.870) {Decay and weak source};
\node[wfbody] (inputrow1) at (0.180,1.430) {Initial and final multiplets};
\node[wfbody] (inputrow2) at (0.180,1.095) {Valence fields, spin, parity};
\node[wfbody] (inputrow3) at (0.180,0.760) {Four-quark operators $Q_1$--$Q_{10}$};
\draw[draw=craftsBlue!38!white,line width=.35pt] (0.180,0.500) -- (4.420,0.500);
\node[wfcode] at (0.180,0.240) {\wfNo{0}\wfScript{run_su3_pipeline}{3845}};
\node[wfcode] at (0.180,-0.055) {\wfNo{1}\wfScript{weak_operator_compiler}{921}};
\node[wfcode] at (0.180,-0.355) {\wfNo{}\wfScript{project_hamiltonian}{1213}};
\path[fill=craftsGreen!5!white,draw=craftsGreen!72!white,line width=.52pt,rounded corners=2.1pt] (5.3,1.16) rectangle (10.42,3.65);
\node[wflabel,text=craftsGreen] (iralabel) at (5.480,3.400) {\wfStage{628}{MODULE 2}};
\node[wftitle] (iratitle) at (5.480,3.040) {Invariant tensors};
\node[wfbody] (irarow1) at (5.480,2.630) {Construct and count singlets};
\node[wfbody] (irarow2) at (5.480,2.235) {First-order breaking with $\hat M$};
\draw[draw=craftsGreen!38!white,line width=.35pt] (5.480,2.000) -- (10.240,2.000);
\node[wfcode] at (5.480,1.735) {\wfNo{2}\wfScript{run_su3_pipeline}{2281}};
\node[wfcode] at (5.480,1.425) {\wfNo{}\wfScript{su3_ira}{338}};
\path[fill=craftsGreen!5!white,draw=craftsGreen!72!white,line width=.52pt,rounded corners=2.1pt] (5.3,-1.82) rectangle (10.42,0.85);
\node[wflabel,text=craftsGreen] (tdalabel) at (5.480,0.600) {\wfStage{654}{MODULES 3--5}};
\node[wftitle] (tdatitle) at (5.480,0.240) {Quark-flow diagrams};
\node[wfbody] (tdarow1) at (5.480,-0.170) {Enumerate Wick contractions};
\node[wfbody] (tdarow2) at (5.480,-0.510) {Convert routings to tensors};
\draw[draw=craftsGreen!38!white,line width=.35pt] (5.480,-0.730) -- (10.240,-0.730);
\node[wfcode] at (5.480,-0.980) {\wfNo{3}\wfScript{universal_wick_tda}{3035}};
\node[wfcode] at (5.480,-1.275) {\wfNo{4}\wfScript{render_tda_tikz}{6540}};
\node[wfcode] at (5.480,-1.570) {\wfNo{5}\wfScript{run_su3_pipeline}{3070}};
\path[fill=craftsPurple!5!white,draw=craftsPurple!72!white,line width=.52pt,rounded corners=2.1pt] (11.12,-0.67) rectangle (16.18,2.52);
\node[wflabel,text=craftsPurple] (basislabel) at (11.300,2.270) {\wfStage{744}{MODULES 6--7}};
\node[wftitle] (basistitle) at (11.300,1.870) {Common flavor basis};
\node[wfbody] (basisrow1) at (11.300,1.430) {Match IRA and TDA spaces};
\node[wfbody] (basisrow2) at (11.300,1.095) {Apply KPW to each orientation};
\node[wfbody] (basisrow3) at (11.300,0.760) {Project onto exchange symmetry};
\draw[draw=craftsPurple!38!white,line width=.35pt] (11.300,0.500) -- (16.000,0.500);
\node[wfcode] at (11.300,0.200) {\wfNo{6}\wfScript{check_tda_ira_equivalence}{677}};
\node[wfcode] at (11.300,-0.155) {\wfNo{7}\wfScript{run_module7_kpw}{3079}};
\path[fill=craftsBlue!5!white,draw=craftsBlue!72!white,line width=.52pt,rounded corners=2.1pt] (0,-6.88) rectangle (4.6,-2.43);
\node[wflabel,text=craftsBlue] (fitlabel) at (0.180,-2.680) {\wfStage{1194}{MODULE 12}};
\node[wftitle] (fittitle) at (0.180,-3.080) {Least-squares fit};
\node[wfbody] (fitrow1) at (0.180,-3.520) {Minimize $\chi^2$ over amplitudes};
\node[wfbody] (fitrow2) at (0.180,-3.925) {Identify flat directions};
\node[wfbody] (fitrow3) at (0.180,-4.330) {Propagate uncertainties};
\draw[draw=craftsBlue!38!white,line width=.35pt] (0.180,-4.570) -- (4.420,-4.570);
\node[wfnote] at (0.180,-4.805) {Fit evaluated by \wfScript{module12_fit}{644}};
\node[wfcode] at (0.180,-5.175) {\wfScript{module12_producer}{469}};
\node[wfcode] at (0.180,-5.535) {\wfArrow\enspace\wfFile{module12/module12_fit.json}};
\node[wfnote] at (0.180,-5.985) {Report after the fit};
\node[wfcode] at (0.180,-6.300) {\wfScript{run_report}{175}\,\wfArrow\,\wfFile{report/}};
\node[wfcode] at (0.350,-6.640) {\wfFile{run_report.tex}, \wfFile{run_report.pdf}};
\path[fill=craftsEarth!5!white,draw=craftsEarth!72!white,line width=.52pt,rounded corners=2.1pt] (5.3,-6.88) rectangle (10.42,-2.43);
\node[wflabel,text=craftsEarth] (datalabel) at (5.480,-2.680) {\wfStage{1038}{MODULES 10--11}};
\node[wftitle] (datatitle) at (5.480,-3.080) {Observables and data};
\node[wfbody] (datarow1) at (5.480,-3.520) {Match measurements to channels};
\node[wfbody] (datarow2) at (5.480,-3.925) {Select weak sources and inputs};
\node[wfbody] (datarow3) at (5.480,-4.330) {Rates from $\Gamma_f=a^\dagger \mathbf{G}_f a$};
\draw[draw=craftsEarth!38!white,line width=.35pt] (5.480,-4.570) -- (10.240,-4.570);
\node[wfcode] at (5.480,-4.795) {\wfNo{10}\wfScript{su3_streaming_export}{112}};
\node[wfcode] at (5.480,-5.090) {\wfArrow\enspace\wfFile{module10/machine_bundle/}};
\node[wfcode] at (5.860,-5.370) {\wfFile{records.jsonl}, \wfFile{manifest.json}};
\node[wfcode] at (5.480,-5.775) {\wfNo{11}\wfScript{module11_producer}{897}\,\wfArrow\,\wfFile{module11/}};
\node[wfcode] at (5.860,-6.080) {\wfFile{module11_amplitude_tables.json}};
\node[wfcode] at (5.860,-6.365) {\wfFile{module11_observable_map.json}};
\node[wfcode] at (5.860,-6.650) {\wfFile{module11_option_comparison.json}};
\path[fill=craftsPurple!5!white,draw=craftsPurple!72!white,line width=.52pt,rounded corners=2.1pt] (11.12,-6.88) rectangle (16.18,-2.43);
\node[wflabel,text=craftsPurple] (spinlabel) at (11.300,-2.680) {\wfStage{1019}{MODULES 8--9}};
\node[wftitle] (spintitle) at (11.300,-3.080) {Physical channel amplitudes};
\node[wfbody] (spinrow1) at (11.300,-3.520) {Construct the partial waves};
\node[wfbody] (spinrow2) at (11.300,-3.925) {Mix external flavor states};
\node[wfbody] (spinrow3) at (11.300,-4.330) {Sum the ordered amplitudes};
\draw[draw=craftsPurple!38!white,line width=.35pt] (11.300,-4.570) -- (16.000,-4.570);
\node[wfcode] at (11.300,-4.925) {\wfNo{8--9}\hspace{.75em}\wfScript{module8_9_producer}{21}};
\node[wfnote] at (11.300,-5.615) {Shared checkpoint for modules 0--9};
\node[wfcode] at (11.300,-5.960) {\wfScript{integrated_pipeline}{269}};
\node[wfcode] at (11.300,-6.290) {\wfArrow\enspace\wfFile{checkpoints/state.pkl}};
\node[wfnote] at (11.300,-6.640) {\wfFile{state['outputs'][n]} for module $n$};
\path[fill=craftsBlue!5!white,draw=craftsBlue!72!white,line width=.52pt,rounded corners=2.1pt] (0,-8.365) rectangle (4.6,-7.355);
\node[wflabel,text=craftsBlue] (outfitlabel) at (0.180,-7.615) {APPENDIX~\ref{app:worked}};
\node[wfsmall] (outfitrow1) at (0.180,-8.035) {Illustrative fit to $\Bc\to\Bn PP$};
\path[fill=craftsEarth!5!white,draw=craftsEarth!72!white,line width=.52pt,rounded corners=2.1pt] (5.3,-8.365) rectangle (10.42,-7.355);
\node[wflabel,text=craftsEarth] (sourcelabel) at (5.480,-7.615) {EXPERIMENTAL INPUT};
\node[wfsmall] (sourcerow1) at (5.480,-8.035) {Database, literature or user data};
\path[fill=craftsPurple!5!white,draw=craftsPurple!72!white,line width=.52pt,rounded corners=2.1pt] (11.12,-8.365) rectangle (16.18,-7.355);
\node[wflabel,text=craftsPurple] (outamplabel) at (11.300,-7.615) {APPENDIX~\ref{app:scalar-structure}};
\node[wfsmall] (outamprow1) at (11.300,-8.035) {Scalar assignments in $D\to PS$};
\draw[wfline] (4.60,.90) -- (4.94,.90);
\draw[wfline] (4.94,2.39) -- (4.94,-.50);
\draw[wfarrow] (4.94,2.39) -- (5.30,2.39);
\draw[wfarrow] (4.94,-.50) -- (5.30,-.50);
\draw[wfline] (10.42,2.39) -- (10.78,2.39) -- (10.78,-.50) -- (10.42,-.50);
\draw[wfarrow] (10.78,.90) -- (11.12,.90);
\draw[wfarrow] (13.65,-.67) -- (13.65,-2.43);
\draw[wfarrow] (11.12,-3.40) -- (10.42,-3.40);
\draw[wfarrow] (5.30,-3.40) -- (4.60,-3.40);
\draw[wfarrow] (2.30,-6.88) -- (2.30,-7.355);
\draw[wfarrow] (7.86,-7.355) -- (7.86,-6.88);
\draw[wfarrow] (13.65,-6.88) -- (13.65,-7.355);
\end{tikzpicture}
\endgroup
\caption{Modules~0--12 of \CRAFTS{} take a decay request through the construction of physical amplitudes and observables. Numbers beside scripts identify their modules. Arrows from scripts give output paths relative to the run directory.}
\label{fig:workflow}
\end{figure*}

Figure~\ref{fig:workflow} follows a decay mode from the weak Hamiltonian and external hadrons to physical amplitudes and observables. The parent and daughter multiplets specify the decay mode, for example $\Bc\to\Bn P$ or $\Bc\to\Bn S$. Their individual hadron states specify a channel, such as $\Lambda_c^+\to pK^0$ and $\Lambda_c^+\to p a_0(980)^0$. Module~0 fixes the ordered hadrons, their valence assignments, spins and parities, the exchange groups and the external-state phases. Module~1 constructs the four-quark weak sources and reconstructs each source from its color and flavor projections.

Module~2 constructs the IRA basis at zeroth and first order in $\hat M$ and checks its dimension against the singlet multiplicity. Independently, Module~3 generates the Wick contractions, Module~4 draws their inequivalent routings, and Module~5 converts their allowed tensor orientations into TDA columns. Figures~\ref{fig:app-tree-a} and \ref{fig:app-loops} show the resulting tree, penguin and self-energy diagrams for $\Bc\to\Bn PP$. For each weak source, Module~6 tests Eq.~\eqref{eq:rank} and constructs the change of basis between the independent IRA and TDA columns. Module~7 applies the KPW rule to the individual orientations and projects flavor and spin together according to Eq.~\eqref{eq:exchange}, using the angular basis of Module~8. The surviving columns specify a minimal Hamiltonian and its correspondence to the quark-flow diagrams.

Module~8 constructs the partial waves, helicity amplitudes, phase space and daughter spin responses. Module~9 evaluates the weak tensors on the physical channels, mixes the external states and sums their ordered assignments in a common spin frame. In the $\Bc\to\Bn PP$ fit of Appendix~\ref{app:worked}, the two pseudoscalar mesons are in a relative $S$~wave. The baryon recoils against the meson pair in the $^{2}S_{1/2}$ and $^{2}P_{1/2}$ waves. For the loop-free tree Hamiltonian in the $SU(3)_F$ limit with $\lambda_b^{(c)}=0$, the fit assigns a separate set of 17 real reduced amplitudes to each recoil wave, giving 34 real parameters for 49 point measurements. In Appendix~\ref{app:scalar-structure}, \CRAFTS{} constructs the $D\to PS$ channel amplitudes for each scalar assignment and derives the change of basis between the two parametrizations. The coefficient matrices for the $q\bar q$ and $[qq][\bar q\bar q]$ scalar assignments have the same eleven-dimensional column space, so $SU(3)_F$ cannot distinguish the assignments when the singlet and octet reduced amplitudes are unrestricted. 

Module~10 connects the $SU(3)_F$ channel amplitudes to the experimental decay database. The database covers the physical channels of each registered nonleptonic charm and bottom decay mode, including modes with no eligible measurement. Table~\ref{tab:db} gives the coverage by parent multiplet and final-state multiplicity. The release through 8 November 2026 covers 193 two-, three- and four-body modes, with measurements in 34 modes and 441 channel records. The 860 measurement groups comprise 722 original measurements and 138 entries from Particle Data Group (PDG) summaries~\cite{ParticleDataGroup:2026mpi}. A measurement group collects the numerical forms of the same measurement, such as a published ratio and the absolute branching fraction obtained from it. The 860 groups contain 1,123 such representations. By default, \CRAFTS{} retrieves the database from \url{https://github.com/Charmfield/CRAFTS-database} when first needed.

\begin{table*}[tbp]
\caption{\label{tab:db}
Published database coverage through 8 November 2026. The first three numerical columns count registered decay modes by final-state multiplicity. The last two count modes with measurements and physical channels with a populated database record, respectively. Subscripts on the parent multiplets give their flavor representations.}
\begin{ruledtabular}
\begin{tabular}{lccccc}
Parent & Two-body & Three-body & Four-body & Modes with data & Channel records \\
\hline
$D_{\overline{\mathbf{3}}}$ & 9 & 4 & 5 & 12 & 272 \\
$\overline B_{\overline{\mathbf{3}}}$ & 14 & 12 & 26 & 1 & 1 \\
$(\Bc)_{\overline{\mathbf{3}}}$ & 7 & 6 & 8 & 9 & 133 \\
$(\Bc)_{\mathbf{6}}$ & 8 & 6 & 8 & 8 & 13 \\
$(\Bb)_{\overline{\mathbf{3}}}$ & 8 & 12 & 20 & 4 & 22 \\
$(\Bb)_{\mathbf{6}}$ & 8 & 12 & 20 & 0 & 0 \\
\hline Total & 54 & 52 & 87 & 34 & 441 \\
\end{tabular}
\end{ruledtabular}
\end{table*}

Each record identifies the parent, the daughters, the measurement and its source, the sample, the normalization channel, the uncertainties and any resonance or phase-space selection. Two- and three-body records include eligible angular observables with their axes and signs. Four-body records contain full-phase-space branching fractions, ratios and limits. The analysis can use the published database or a user-supplied collection in the same format. For a decay mode outside the collection, Module~10 searches the original literature and the references in the corresponding PDG listings~\cite{ParticleDataGroup:2026mpi}. Alternative representations of a single measurement enter the fit once. For an external normalization, the user can select a published measurement or the PDG value, or supply a value and its uncertainty. A measured product of branching fractions involving a scalar daughter can likewise determine the parent branching fraction once the secondary branching fraction is selected. Table~\ref{tab:app-fit-data} identifies the experimental observable, source and fitted value for each measurement in the $\Bc\to\Bn PP$ analysis, including the external normalization for derived branching fractions.

In Module~11 the user selects the weak contributions and the order in flavor breaking, chooses real or complex reduced amplitudes and specifies the remaining experimental and numerical inputs. The charm tree options include retaining the full CKM factors or setting $\lambda_b^{(c)}=0$. The tree projection keeps loop-free current--current contractions. The full calculation also includes contractions of $Q_1,Q_2$ in which a quark line joins the two currents or closes on a single current, as well as contributions from the penguin operators $Q_3$--$Q_{10}$. Custom choices select sources and topological diagrams from this construction. Masses, lifetimes, mixing parameters and normalizations are taken from the PDG or supplied by the user. For the selected model, the module gives the minimal amplitude basis and expresses each measured observable in terms of the reduced amplitudes. For $\Bc\to\Bn PP$, Table~\ref{tab:app-inputs} gives the adopted masses, lifetimes and mixing parameters. Table~\ref{tab:app-options} gives the parameter count for each choice of weak sources and order in flavor breaking.

For $N$ independent complex reduced amplitudes, removing a common phase gives a nominal count of $2N-1$ real fit parameters. The fit option with real reduced amplitudes has $N$ real fit parameters and retains the weak phases. Module~12 fits when the number of point measurements exceeds the number of real fit parameters. For each point measurement $i$, let $y_i$ be the measured central value and $y_i^{\mathrm{th}}(a)$ the prediction at amplitude parameters $a$. Taking $\sigma_i$ to be the experimental uncertainty on the side toward the prediction, the fit minimizes
\begin{equation}
 \chi^2(a)=\sum_i\frac{\bigl[y_i^{\mathrm{th}}(a)-y_i\bigr]^2}{\sigma_i^2}.
 \label{eq:objective}
\end{equation}
We assume independent experimental errors for all point measurements, including those in different decay channels. The covariance matrix in Eq.~\eqref{eq:objective} is therefore diagonal, with each variance given by the sum of the squared uncertainty components for that measurement. Phase differences are taken modulo $2\pi$. Levenberg--Marquardt minimization~\cite{Levenberg:1944,Marquardt:1963} uses 10,000 seeded starts. After minimization we sum all open channels of the fitted mode for each parent, including unmeasured channels. We transform each neutral-kaon leg back to the orthonormal $K^0,\bar K^0$ basis before applying the identical-particle factors in Eq.~\eqref{eq:width}. This retains the interference associated with $\langle K_S^0|K_L^0\rangle=|p_K|^2-|q_K|^2$. We add the disjoint PDG contributions and require the sum to be below one. A single kaon tag fixes one orthogonal component, or the full rate if strangeness permits only one flavor. For two measured tags with the same recoil we use the upper edge of the allowed interference range. Intermediate resonances enter through their final states. Experimental upper limits are checked at the fitted point. The residual Jacobian identifies locally unconstrained parameter directions. Table~\ref{tab:app-covariance} lists the parameter values at the selected minimum and the conditional covariance of the individually determined parameters.

We compare the accepted parameter points using $\Delta\chi^2/\nu=(\chi_k^2-\chi_{\min}^2)/\nu$, where $\chi_k^2$ is the objective at the parameter point from start $k$, $\chi_{\min}^2$ is the lowest value among the accepted points and $\nu$ is the nominal number of degrees of freedom. Figure~\ref{fig:three-starts} shows this distribution for $\Bc\to\Bn PP$. Points with $\Delta\chi^2/\nu<1$ have comparable reduced $\chi^2$ values. Independent measurements or additional dynamical assumptions are needed to distinguish them when their predictions differ. Table~\ref{tab:app-predictions} illustrates the predictions at the selected minimum.

\section{Comparison with published analyses and database fits}
\label{sec:tests}

\begin{table}[htbp]
\caption{\label{tab:literature-comparison}
Agreement between \CRAFTS{} results and published analyses. Amplitude spaces agree when their coefficient matrices span the same space over the full set of channels. Agreement for a published channel requires every coefficient to match in magnitude and sign in the stated convention. The observable comparisons use the inputs of the corresponding analysis.}
\begin{ruledtabular}
\begin{tabular}{p{.50\columnwidth}ccc}
\CRAFTS{} result & Compared & Agree & Differ\\
\hline
Complete IRA spaces & 23 & 23 & 0\\
Complete TDA spaces & 23 & 23 & 0\\
\raggedright Signed amplitudes in published tables & 880 & 855 & 25\\
\raggedright Amplitude and observable identities & 80 & 80 & 0\\
Numerical observables & 35 & 35 & 0\\
\end{tabular}
\end{ruledtabular}
\end{table}

\begin{table*}[tbp]
\caption{\label{tab:database-fit-accuracy}
Complete passes divided by trials for each decay mode, and mean scores out of 100 for the unaided trials.}
\begin{ruledtabular}
\begin{tabular}{lcccccc}
& \multicolumn{3}{c}{GPT-6.2-Sol} & \multicolumn{3}{c}{DeepSeek-V4.1-Flash}\\
\cline{2-4}\cline{5-7}
Decay mode & With \CRAFTS{} & Unaided & Mean score & With \CRAFTS{} & Unaided & Mean score\\
\hline
$\Bc\to\Bn P$ & $1/1$ & $0/10$ & 67.6 & $1/1$ & $0/10$ & 16.1\\
$\Bc\to\Bn V$ & $1/1$ & $0/10$ & 88.3 & $1/1$ & $0/10$ & 14.0\\
$\Bc\to\mathbf{B}_D P$ & $1/1$ & $0/10$ & 77.1 & $1/1$ & $0/10$ & 21.9\\
$\Bc\to\Bn PP$ & $1/1$ & $0/10$ & 68.0 & $1/1$ & $0/10$ & 12.4\\
\hline
All modes & $4/4$ & $0/40$ & 75.25 & $4/4$ & $0/40$ & 16.10\\
\end{tabular}
\end{ruledtabular}
\end{table*}

\begin{table*}[tp]
\caption{\label{tab:database-fit-times}
Mean wall time in minutes from assignment to first submission. Unaided times include literature searches and reading.}
\begin{ruledtabular}
\begin{tabular}{lcccc}
& \multicolumn{2}{c}{GPT-6.2-Sol} & \multicolumn{2}{c}{DeepSeek-V4.1-Flash}\\
\cline{2-3}\cline{4-5}
Decay mode & With \CRAFTS{} & Unaided & With \CRAFTS{} & Unaided\\
\hline
$\Bc\to\Bn P$ & 17.11 & 24.29 & 9.14 & 11.43\\
$\Bc\to\Bn V$ & 16.79 & 21.94 & 7.03 & 8.97\\
$\Bc\to\mathbf{B}_D P$ & 13.78 & 23.60 & 9.16 & 9.80\\
$\Bc\to\Bn PP$ & 16.87 & 24.21 & 15.08 & 9.77\\
\hline
All modes & 16.14 & 23.51 & 10.10 & 9.99\\
\end{tabular}
\end{ruledtabular}
\end{table*}

The comparison with thirteen published analyses uses the weak Hamiltonian, order in flavor breaking, external-state phases and numerical inputs of each paper. It covers $\Bc\to\Bn P$~\cite{Geng:2019xbo,Zhong:2024qqs,Yang:2025orn}, $\Bc\to\Bn V$~\cite{Geng:2020zgr,Wu:2026cyf}, $\Bc\to\mathbf{B}_D P$~\cite{Geng:2019awr,Geng:2025wfi,Wang:2024nxb}, $\Bc\to\Bn PP$~\cite{Geng:2018upx,Cen:2019ims}, $D\to PP$~\cite{Cheng:2010ry}, $D\to VP$~\cite{Cheng:2019ggx} and $\overline B\to PP$~\cite{He:2018php}. Complete parametrizations with the same weak operators, external states and dynamical constraints are related by a single change of reduced basis for each weak source and irreducible representation. Table~\ref{tab:literature-comparison} shows agreement for every tested IRA and TDA space, all 80 amplitude and observable identities and all 35 numerical observables. Of the 25 differences among the printed channel amplitudes, 14 are overall signs and 11 concern a relative coefficient or normalization.

For each of the four baryon decay modes, each language model performed one trial with \CRAFTS{} and ten unaided trials in independent sessions. All trials used the same database records, PDG inputs and loop-free tree Hamiltonian in the $SU(3)_F$ limit, with real reduced amplitudes and $\lambda_b^{(c)}=0$. The assisted trials followed the prescribed workflow. Unaided trials could use the primary literature and general-purpose numerical software. A complete pass required independently constructed IRA and TDA bases, their equivalence for each weak source before and after the KPW and exchange projections, and correct physical observables and numerical results under the fit criterion in Section~\ref{sec:crafts}. For a fit, the referee used the submitted change of basis to evaluate the observables and $\chi^2$ at the reported point. Timing ran from assignment to first submission and included literature searches and reading.

We scored each unaided first submission out of 100 for agreement with the \CRAFTS{} reference. For all four decay modes, we assigned up to 40 points for the weak Hamiltonian and the construction and projection of the IRA and TDA bases, 35 for signed channel amplitudes and expressions for rates and spin observables, 20 for numerical results, and 5 for the reproducibility of verified results. Table~\ref{tab:database-fit-accuracy} gives the complete-pass counts and the mean of the ten unaided scores per mode. Each model passed all four assisted trials and none of its forty unaided trials. Table~\ref{tab:database-fit-times} gives the mean analysis time for each model and decay mode.

\section{Conclusion and outlook}
\label{sec:conclusion}

\CRAFTS{} enables a language-model agent to derive and fit flavor amplitudes for nonleptonic decays of charm and bottom hadrons. Given the external multiplets and the four-quark weak Hamiltonian, the skill constructs the IRA and TDA bases independently and determines the change of basis for each weak source. This correspondence translates color constraints on individual quark contractions into relations among invariant amplitudes. The skill imposes particle exchange on flavor, spin and orbital motion together and reduces the surviving amplitudes to a minimal basis in the symmetry limit or through first order in flavor breaking. Fitting the common reduced amplitudes to branching fractions and polarizations in the experimental decay database gives predictions for other channels of the same decay mode. Appendix~\ref{app:worked} illustrates such a fit, while Appendix~\ref{app:scalar-structure} uses the amplitude basis alone to test whether flavor data can distinguish two scalar-meson assignments. In the conventions of the published analyses, \CRAFTS{} reproduces the tested amplitude spaces and numerical observables. With the same inputs, each agent passed all four trials with \CRAFTS{} and none of its forty unaided trials. Automating the amplitude construction and fit makes it easier for experimentalists to compare $SU(3)_F$ predictions with measured branching fractions and polarizations. It can also speed the development of flavor-symmetry methods by letting researchers test which channel relations survive changes in the weak Hamiltonian or first-order flavor breaking.

A future extension would use the measured Dalitz plot of a three-body decay for a joint fit to the resonant amplitudes feeding that final state. Each $SU(3)_F$ production amplitude would multiply the corresponding resonance line shape and angular function in the coherent sum. Interference where resonance bands overlap would then constrain the relative production phases~\cite{LHCb:DplusThreePionDalitz,LHCb:BplusThreePionDalitz}. Direct CP violation observed in charm mesons and bottom baryons~\cite{LHCb:2019hro,LHCb:2025ray} also motivates the study of the direct CP asymmetry, the particle partial width minus its CP-conjugate width, divided by their sum. For contributions with different weak phases, this asymmetry depends on the relative strong phases of the complex production amplitudes and on the phase variation of the resonance line shapes across the Dalitz plot. The fitted amplitudes could thus be used to study local asymmetries in CP-conjugate regions and to test flavor relations among CP rate differences in future experiments.

\textbf{Code and data availability.}
The source code for \CRAFTS{} is publicly available at
\url{https://github.com/Charmfield/CRAFTS}
(commit \href{https://github.com/Charmfield/CRAFTS/commit/b064005ec9f521002abdcd4a46f762cec452fb57}{\texttt{b064005ec9f5}}).
The experimental decay database used in this work is available at
\url{https://github.com/Charmfield/CRAFTS-database}
(commit \href{https://github.com/Charmfield/CRAFTS-database/commit/6908c0d54983c16ba6f5197d1dd08a7db9c0dea9}{\texttt{6908c0d54983}}).

\begin{acknowledgments}
The authors take responsibility for the results obtained with the assistance of artificial intelligence and for their interpretation. This work was supported in part by the National Natural Science Foundation of China under Grant Nos. 12547104 and 12575096.
\end{acknowledgments}

\textit{Note added.}
While this work was in preparation, Zhang, Wang, and Xu introduced
flavorSU(3)~\cite{Zhang:2026flavorsu}, a related agent for deriving irreducible $SU(3)_F$ amplitudes for heavy-hadron weak decays.

\appendix
\section{A complete run for \texorpdfstring{$\Bc\to\Bn PP$}{Bc to Bn PP}}
\label{app:worked}

This appendix illustrates the \CRAFTS{} workflow for $\Bc\to\Bn PP$ using the accepted parameter set with the lowest $\chi^2$ as an example. A language-model agent ran Modules~0--12 from the request below and the nine choices in Section~\ref{app:choices}. From these inputs it generated the quark-flow diagrams, constructed the minimal Hamiltonian and the channel amplitudes, and performed the fit without manual intervention. The explicit IRA and TDA tensors give independent constructions of the coefficients used in the fit.

\subsection{Input particles and weak tensors}

\par\noindent\begin{minipage}{\linewidth}
\begin{lstlisting}[style=craftsdialogue]
Use CRAFTS to analyze \(\mathbf B_c(\overline{\mathbf{3}})\to\mathbf B_n(\mathbf{8})PP\) with \(P\) for pseudoscalar nonets. Use the experimental database and fit the selected data.
\end{lstlisting}
\end{minipage}\par

\textit{Module 0.} The parent and daughter baryons have spin and parity $1/2^+$, and each meson has $0^-$. Interchanging the two ordered meson slots exchanges the whole pseudoscalar fields. Expanding the two fields selects the meson pair in each channel, such as $\pi^+\pi^0$ or $\pi^0\pi^0$. The width is evaluated for an unpolarized parent. The angular distribution retains the daughter-baryon spin and the dependence on the parent polarization.

The components $(\Bc)_i$ of the charm antitriplet are $\Xi_c^0$, $-\Xi_c^+$ and $\Lambda_c^+$ in $u,d,s$ order. In the same order, the baryon and meson matrices are~\cite{deSwart:1963pdg,Savage:1989qr,Geng:2018upx}
\begingroup\setlength{\arraycolsep}{3pt}
\begin{widetext}
\begin{equation}
 \resizebox{.88\linewidth}{!}{$\displaystyle
 \Bn=\begin{pmatrix}
 \Lambda/\sqrt6+\Sigma^0/\sqrt2&\Sigma^+&p\\
 \Sigma^-&\Lambda/\sqrt6-\Sigma^0/\sqrt2&n\\
 \Xi^-&\Xi^0&-2\Lambda/\sqrt6
 \end{pmatrix},
 \qquad
 P=\begin{pmatrix}
 \pi^0/\sqrt2+\eta_8/\sqrt6&\pi^+&K^+\\
 \pi^-&-\pi^0/\sqrt2+\eta_8/\sqrt6&K^0\\
 K^-&\bar K^0&-2\eta_8/\sqrt6
 \end{pmatrix}+\frac{\eta_1}{\sqrt3}\,\mathbb{1}$}.
 \label{eq:app-fields}
\end{equation}
\end{widetext}\endgroup
Here $\eta_8$ and $\eta_1$ denote the octet and singlet pseudoscalar isoscalars and $\mathbb{1}$ is the $3\times3$ identity matrix. Both the IRA and Wick contractions use the outgoing matrices $\Bn^{\mathrm T}$ and $P^{\mathrm T}$, where $\mathrm T$ denotes transposition.

\textit{Modules 1 and 2.} The run expressed the ten four-quark operators $Q_1$--$Q_{10}$ in terms of the ten color-definite sources $O_\pm^{(n)}$ using Eqs.~\eqref{eq:tree-basis}--\eqref{eq:color}. The flavor projections reconstructed the ordered weak tensor of every source. Fifteen nonzero source--representation sectors at zeroth order and their fifteen first-order counterparts entered the IRA enumeration. For the ordered meson slots the zeroth-order current--current $\overline{\mathbf{6}}$ and $\mathbf{15}$ sectors had ranks 19 and 27, respectively. A single octet insertion gave ranks 79 and 125 in the corresponding sectors. These ranks refer to ordered tensors before the exchange projection and the insertion of physical CKM components.

In the light-index order $u,d,s$, the nonvanishing ordered current--current components before projection onto irreducible representations are
\begin{equation}
\begin{aligned}
H^{31}{}_{2}&=V_{cs}^*V_{ud}, & H^{21}{}_{2}&=V_{cd}^*V_{ud},\\
 H^{31}{}_{3}&=V_{cs}^*V_{us}, & H^{21}{}_{3}&=V_{cd}^*V_{us}.
\end{aligned}
\label{eq:app-weak-components}
\end{equation}
The upper indices of $H^{ij}{}_{k}$ in Eq.~\eqref{eq:app-weak-components} correspond to the quark on the charm current and the produced $u$ quark, respectively. The lower index labels the antiquark from the second current. Table~\ref{tab:app-space-ranks} includes the symmetric and antisymmetric triplet traces $\mathbf{3}_S,\mathbf{3}_A$. The subscripts $\mathrm P$ and $\mathrm{EW}$ on the other triplets identify the combinations fixed by the light QCD-penguin sum and by the electroweak charge matrix, respectively.

\subsection{Quark-flow diagrams and the equivalence of IRA and TDA}

\begin{figure*}[!tp]
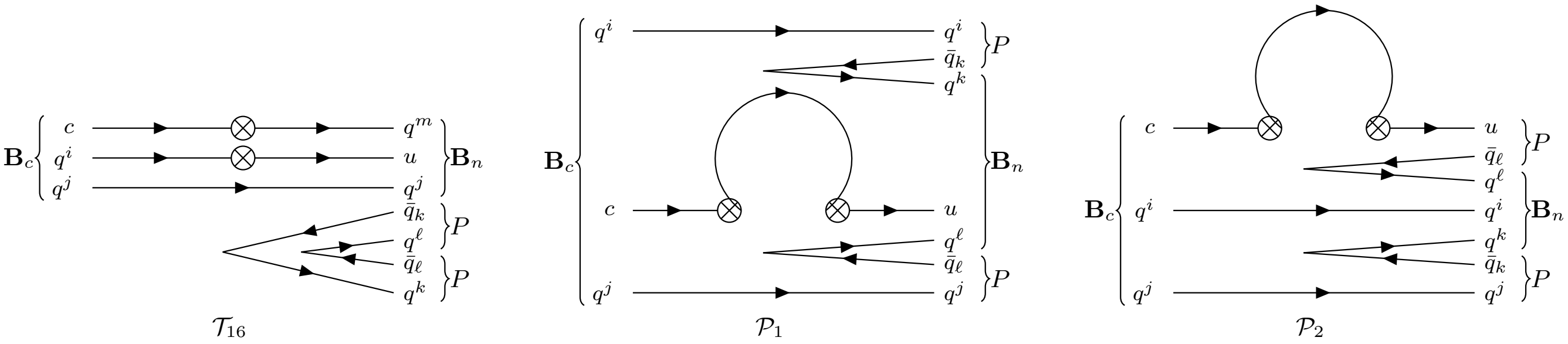

\centering
\begin{minipage}[b]{.32\linewidth}\centering
\resizebox{\linewidth}{!}{%

}\end{minipage}
\par\vspace{1.8mm}
\caption{Quark-flow diagrams $\mathcal{T}_1$--$\mathcal{T}_{16}$ and $\mathcal{P}_1,\mathcal{P}_2$ for $\Bc\to\Bn PP$. The $\mathcal{T}_i$ are tree diagrams with no internal contraction of weak fields. In the penguin diagrams $\mathcal{P}_i$ an internal quark line joins the two weak currents. In the self-energy diagrams $\mathcal{E}_i$ both ends of that line belong to the same weak current. Crossed dots mark the currents, unmarked pair vertices create vacuum pairs, and the braces at right identify the baryon and the two pseudoscalar mesons. The tree fit uses all sixteen $\mathcal{T}_i$. After the KPW projection the color-symmetric current--current source contributes to $\mathcal{T}_2,\mathcal{T}_3,\mathcal{T}_9,\mathcal{T}_{10},\mathcal{T}_{11}$.}
\label{fig:app-tree-a}
\end{figure*}

\begin{figure*}[!tp]
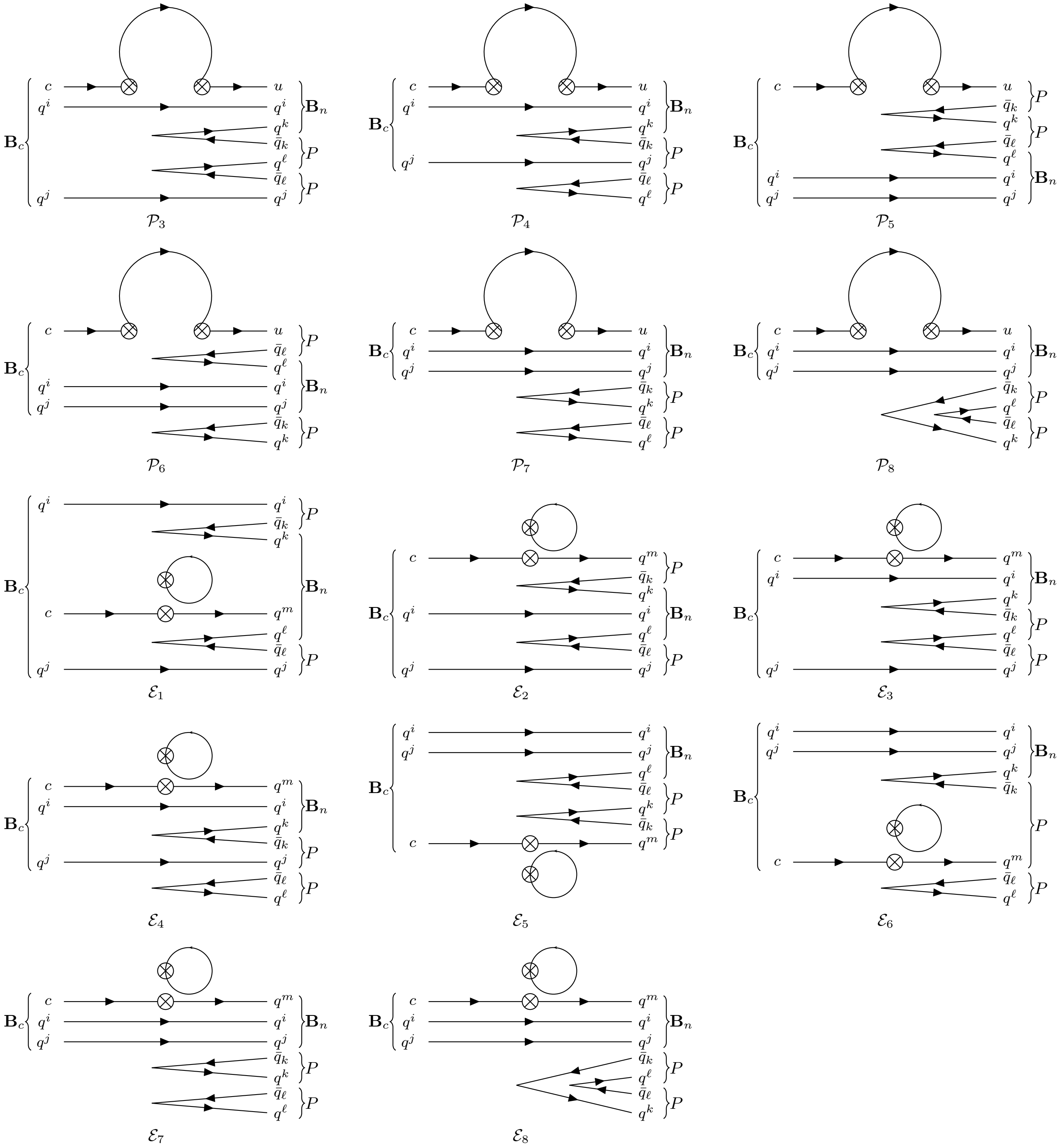

\centering
\begin{minipage}[b]{.32\linewidth}\centering
\resizebox{\linewidth}{!}{%

}\end{minipage}
\hfill
\begin{minipage}[b]{.32\linewidth}\strut\end{minipage}
\par\vspace{1.8mm}
\caption{Penguin diagrams $\mathcal{P}_3$--$\mathcal{P}_8$ and self-energy diagrams $\mathcal{E}_1$--$\mathcal{E}_8$ for $\Bc\to\Bn PP$. In $\mathcal{P}_i$ the internal quark line connects the two crossed dots. In $\mathcal{E}_i$ the quark and antiquark fields of a single weak current contract, forming the loop attached to one crossed dot. In both classes each operator contribution retains its Wilson coefficient and CKM factor.}
\label{fig:app-loops}
\end{figure*}

Module~3 assigns the weak fields, initial spectators and vacuum pairs to the three outgoing hadrons. The 55 diagram realizations reduce to 32 distinct quark routings, which Module~4 draws individually. Figure~\ref{fig:app-tree-a} displays the tree diagrams $\mathcal{T}_1$--$\mathcal{T}_{16}$ and the first two inter-current penguin diagrams $\mathcal{P}_1,\mathcal{P}_2$. Figure~\ref{fig:app-loops} displays the remaining penguin diagrams $\mathcal{P}_3$--$\mathcal{P}_8$ and the self-energy diagrams $\mathcal{E}_1$--$\mathcal{E}_8$, in which a single weak current contracts with itself. The label $u$ denotes the up quark produced at the weak vertex. Module~5 retains the independent tensor orientations within each diagram. In the selected tree fit, for example, $\mathcal{T}_1$ carries an antisextet contribution, while $\mathcal{T}_2$ has independent orientations in both weak representations.

For the current--current $\overline{\mathbf{6}}$ in the $SU(3)_F$ limit, the 120 index pairings reduce to 30 canonical IRA candidates. Eleven linear relations leave 19 independent columns. The TDA gives 159 source-compatible raw orientation columns and 40 columns grouped by diagram, also of rank 19. For a tree diagram the superscript on its tensor contraction specifies the weak representation, and the bracketed index numbers the orientation before meson exchange. With $P_a$ and $P_b$ in the first and second meson slots, respectively, the first antisextet orientation of $\mathcal{T}_1$ is
\begin{equation}
\begin{aligned}
\mathcal{T}_1^{(\overline{\mathbf{6}})}[1]&=(\Bc)^{mn}\widehat H(\overline{\mathbf{6}})^{k\ell}{}_{i}(\Bn^{\mathrm{T}})_{jk\ell}
            (P_a^{\mathrm{T}})^{i}{}_{m}(P_b^{\mathrm{T}})^{j}{}_{n}\\
 &=(\Bc)_r\varepsilon^{mnr}\widehat H(\overline{\mathbf{6}})^{k\ell}{}_{i}
       \varepsilon_{jks}(\Bn^{\mathrm{T}})^{s}{}_{\ell}
            (P_a^{\mathrm{T}})^{i}{}_{m}(P_b^{\mathrm{T}})^{j}{}_{n}.
\end{aligned}
\label{eq:app-wick}
\end{equation}
Here $\widehat H(\overline{\mathbf{6}})^{jk}{}_{i}=\varepsilon^{jk\ell}H(\overline{\mathbf{6}})_{i\ell}$ is the antisextet weak tensor. In the second line, $\varepsilon^{mnr}$ and $\varepsilon_{jks}$ convert the initial and final baryon tensors, respectively, to the multiplet conventions of Eq.~\eqref{eq:app-fields}, with $\varepsilon^{123}=\varepsilon_{123}=1$. Both weak quarks reach the outgoing baryon in this orientation, so the antisymmetric color source contributes before the meson exchange sum.

\textit{Modules 6 and 7.} For a fixed source and breaking order, every closed Wick tensor is an invariant of the declared external representations. Its column therefore lies in the IRA space. For weak representation $\mathsf{R}_H$, the multiplicity of the singlet in
\begin{equation}
 \overline{\mathbf{3}}\otimes \mathsf{R}_H\otimes\mathbf{8}
 \otimes(\mathbf{8}\oplus\mathbf{1})\otimes(\mathbf{8}\oplus\mathbf{1})
 \label{eq:app-lr-product}
\end{equation}
is an independent upper bound on the ordered TDA rank. At first order one further octet is inserted. The ordered IRA enumeration attains this bound. The TDA matrix attains the same rank modulo each of the primes 1,000,003, 1,000,033 and 1,000,037. A minor of that order that is nonzero modulo any one of these primes is nonzero in characteristic zero. The ordered IRA and TDA therefore span the same space for this weak representation and breaking order. Table~\ref{tab:app-space-ranks} gives the common IRA, TDA and joined ranks for every contributing weak source at each projection stage.

\begin{table*}[tp]
\caption{\label{tab:app-space-ranks}
Three-body ranks by color source and weak representation. Each entry is the common rank of the IRA matrix, the TDA matrix and their concatenation in Eq.~\eqref{eq:rank}. At each stage, the first column counts independent tensors in the $SU(3)_F$ limit. The second counts only the first-order breaking tensors, each with one mass-octet insertion. The last pair gives the exchange-even rank per recoil wave. Inserting the physical weak tensors can make columns from different sources linearly dependent.}
\begin{ruledtabular}
\begin{tabular}{cccccccc}
Weak source & Representation & \multicolumn{2}{c}{Ordered} & \multicolumn{2}{c}{After KPW} & \multicolumn{2}{c}{After exchange}\\
& & $SU(3)_F$ limit & First order & $SU(3)_F$ limit & First order & $SU(3)_F$ limit & First order\\
\hline
$O_{+}^{(1)}$ & $\mathbf{15}$ & 27 & 125 & 14 & 84 & 7 & 42\\
$O_{+}^{(1)}$ & $\mathbf{3}_S$ & 17 & 63 & 17 & 63 & 9 & 33\\
$O_{-}^{(1)}$ & $\overline{\mathbf{6}}$ & 19 & 79 & 19 & 79 & 10 & 41\\
$O_{-}^{(1)}$ & $\mathbf{3}_A$ & 17 & 63 & 17 & 63 & 9 & 33\\
$O_{+}^{(2)}$ & $\mathbf{3}_S$ & 17 & 63 & 17 & 63 & 9 & 33\\
$O_{-}^{(2)}$ & $\mathbf{3}_A$ & 17 & 63 & 17 & 63 & 9 & 33\\
$O_{+}^{(3)}$ & $\mathbf{3}_{\mathrm{P}}$ & 17 & 63 & 17 & 63 & 9 & 33\\
$O_{-}^{(3)}$ & $\mathbf{3}_{\mathrm{P}}$ & 17 & 63 & 17 & 63 & 9 & 33\\
$O_{+}^{(4)}$ & $\mathbf{15}$ & 27 & 125 & 14 & 84 & 7 & 42\\
$O_{+}^{(4)}$ & $\mathbf{3}_{\mathrm{EW}}$ & 17 & 63 & 17 & 63 & 9 & 33\\
$O_{-}^{(4)}$ & $\mathbf{15}$ & 27 & 125 & 27 & 125 & 14 & 65\\
$O_{-}^{(4)}$ & $\mathbf{3}_{\mathrm{EW}}$ & 17 & 63 & 17 & 63 & 9 & 33\\
$O_{+}^{(5)}$ & $\mathbf{15}$ & 27 & 125 & 14 & 84 & 7 & 42\\
$O_{+}^{(5)}$ & $\mathbf{3}_S$ & 17 & 63 & 17 & 63 & 9 & 33\\
$O_{-}^{(5)}$ & $\mathbf{3}_A$ & 17 & 63 & 17 & 63 & 9 & 33\\
\end{tabular}
\end{ruledtabular}
\end{table*}

After the KPW projection, the surviving TDA columns in IRA coordinates span the allowed subspace. A basis of their left null space gives all independent linear constraints on the IRA coefficients. The forward and reverse rational maps multiply to the identity in each of the 30 ordered comparisons and the 28 distinct KPW cases. The two spin-zero mesons are in a relative $S$~wave. Bose symmetry therefore selects the exchange-even two-meson flavor tensor for both baryon recoil waves. Applying the same simultaneous exchange sum to both representations gives the last two columns of Table~\ref{tab:app-space-ranks}. For the current--current sources at zeroth order the $\mathbf{15}$ changes from 27 ordered directions to 14 after KPW and seven per wave after exchange. The antisextet has the corresponding ranks 19, 19 and ten.

With all weak sources through first order in flavor breaking, the physical coefficient matrix has 1,394 candidate columns labeled by source and recoil wave, and 658 nonzero rows labeled by channel, wave and CKM factor. The IRA and TDA expansions in a common basis give identical entries and rank 286. Selecting the loop-free current--current sources at zeroth order and setting $\lambda_b^{(c)}=0$ leaves ten independent antisextet amplitudes and seven independent $\mathbf{15}$ amplitudes per recoil wave. The selected fit retains all 16 tree diagrams. The five tree diagrams with nonzero $\mathbf{15}$ support are $\mathcal{T}_2,\mathcal{T}_3,\mathcal{T}_9,\mathcal{T}_{10},\mathcal{T}_{11}$. Equations~\eqref{eq:app-heff}--\eqref{eq:app-map} below give a constructive two-way map on this selected space.

\subsection{Partial waves and physical states}

\textit{Module 8.} The two mesons are coupled first in a relative $S$~wave. For the $^{2}S_{1/2}$ and $^{2}P_{1/2}$ recoil waves ($w=S,P$), $\widehat{\mathcal{A}}^{\,w}(f)$ denotes the reduced amplitude of Eq.~\eqref{eq:ls} with $\mathsf{s}=1/2$. Including the spherical-harmonic normalization gives $\mathsf{S}_f=\widehat{\mathcal{A}}^{\,S}(f)/(4\pi)$ and $\mathsf{P}_f=\mathsf{q}_B\,\widehat{\mathcal{A}}^{\,P}(f)/(4\pi)$, where $\mathsf{q}_B$ is the magnitude of the baryon momentum in the parent rest frame at the given two-meson invariant mass. For the outer Jacobi coupling the spin-zero meson pair is daughter~1. Its momentum points opposite to the baryon direction $\hat{\boldsymbol n}_B$. For a positive-helicity baryon, $h_1-h_2=-1/2$ in Eq.~\eqref{eq:ls}, for which the $L=1$ Clebsch--Gordan coefficient is $+1/\sqrt3$. With $\boldsymbol\sigma$ the Pauli matrices, the spin amplitude is $\mathcal{M}_f=\mathsf{S}_f+\mathsf{P}_f\boldsymbol\sigma\cdot\hat{\boldsymbol n}_B$. Overbars denote integration over the selected region of three-body phase space. With measure $d\Phi_3$, the integrated Lee--Yang parameters satisfy~\cite{Geng:2018upx,Cen:2019ims,Geng:2024sgq,Lee:1957qs}
\begin{equation}
\begin{aligned}
 \bar\alpha+i\bar\beta &=
 \frac{2\int d\Phi_3\,\mathsf{S}_f^*\mathsf{P}_f}{\int d\Phi_3\,\bigl(|\mathsf{S}_f|^2+|\mathsf{P}_f|^2\bigr)}\\
 \bar\gamma &=
 \frac{\int d\Phi_3\,\bigl(|\mathsf{S}_f|^2-|\mathsf{P}_f|^2\bigr)}
      {\int d\Phi_3\,\bigl(|\mathsf{S}_f|^2+|\mathsf{P}_f|^2\bigr)} .
\end{aligned}
\label{eq:app-angular}
\end{equation}
Integration of the bilinears gives $\bar\alpha^2+\bar\beta^2+\bar\gamma^2\leq1$. The transverse spin angle is $\operatorname{atan2}(\bar\beta,\bar\gamma)$. The polarimeter components $\bar\alpha_x,\bar\alpha_y,\bar\alpha_z$ multiply the three components of the parent polarization in the angular distribution. In the aligned frame the $z$ axis is opposite the baryon direction, the $x$ axis lies toward the second meson in the decay plane and $y$ completes the right-handed triad. For an unpolarized parent, $\bar\alpha$ is the daughter-baryon polarization along $\hat{\boldsymbol n}_B$. In the stated parent axes the model gives $\bar\alpha_x=\bar\alpha_y=0$ and $\bar\alpha_z=-\bar\alpha$. These conventions follow the definitions of the three-body partial waves and the measured parent polarimeter~\cite{Cen:2019ims,Geng:2024sgq,LHCb:2023crj}.

\textit{Module 9.} The three parents, eight daughter baryons and two nine-component meson slots gave 1,944 ordered assignments. Exchange identifies 1,080 distinct flavor-basis channels. Of these, 796 violate charge conservation, 50 require a flavor change absent from the weak Hamiltonian, and 234 have a nonzero amplitude. Projecting the neutral kaons and isoscalars onto their mass eigenstates gives 265 channels before the kinematic thresholds are applied. Each has its own symmetry factor, mass-dependent phase space and spin response.

In the convention $\mathrm{CP}|K^0\rangle=-|\bar K^0\rangle$, we use $|p_K|^2+|q_K|^2=1$ and $q_K/p_K=-(1-\epsilon_K)/(1+\epsilon_K)$, where $\epsilon_K$ parametrizes indirect CP violation in neutral-kaon mixing~\cite{ParticleDataGroup:2026mpi,Bigi:1994aw,Rosner:2006bw}. For the numerical results below we apply the inverse mixing relation to the neutral-kaon flavor amplitudes exported by \CRAFTS{}. For each recoil wave this gives
\begin{equation}
\begin{aligned}
\widehat{\mathcal{A}}^{\,w}(\Lambda_c^+\to\Sigma^+ K_L^0 K_L^0)
=&\frac{\widehat{\mathcal{A}}^{\,w}(\Lambda_c^+\to\Sigma^+ K^0 K^0)}{4p_K^2} \\
&-\frac{\widehat{\mathcal{A}}^{\,w}(\Lambda_c^+\to\Sigma^+ K^0\bar K^0)}{2p_Kq_K}.
\end{aligned}
\label{eq:app-kaons}
\end{equation}
The mixed term in Eq.~\eqref{eq:app-kaons} includes both assignments of $K^0\bar K^0$ to the meson slots. Two $\bar K^0$ mesons together with the $\Sigma^+$ would require a strangeness change of $-3$ and give zero for this weak Hamiltonian. The subsequent phase-space integral carries the single symmetry factor $1/2!$ for the identical $K_L^0$ mesons.

\subsection{Experimental inputs and fit options}
\label{app:choices}

\textit{Module 10.} The database contains 93 measurement groups with 135 reported representations for this decay mode. Five of the 135 numerical representations have a zero amplitude in the numerator or denominator, leaving 130 eligible representations in 43 channels. Including the derived absolute branching fractions and the reference-channel entries brings the total to 137 representations. The finite-wave amplitudes approximate the experimental scope specified for each measurement. For the angular measurements the axes, signs and normalizations of $\bar\alpha$ and the parent polarimeter components agree with those in Section~\ref{sec:theory} and Eq.~\eqref{eq:app-angular}~\cite{LHCb:2023crj,Tonani:2022kfj}. Questions Q1--Q4 select four reference branching fractions, two of which also enter the fit as three-body measurements.

\begin{lstlisting}[style=craftsdialogue]
Q1  Which value of \(\mathcal{B}(\Lambda_c^+ \to p K_S^0)\) should the run use?
    Normalizes \(\mathcal{B}(\Lambda_c^+ \to p K_S^0 K_S^0)\), \(\mathcal{B}(\Lambda_c^+ \to p \eta K_S^0)\).
  1  \((1.696\pm 0.033\pm 0.048)\times 10^{-2}\)  (BESIII 2026, direct measurement) [recommended]
  2  \((1.52\pm 0.08\pm 0.03)\times 10^{-2}\)  (BESIII 2016, direct measurement)
  3  \((1.63\pm 0.07)\times 10^{-2}\)  (PDG 2026, PDG value)
     Enter my own value. Type a value and its uncertainty with the unit.
A1  Option 1.
\end{lstlisting}

\begin{lstlisting}[style=craftsdialogue]
Q2  Which value of \(\mathcal{B}(\Xi_c^0 \to \Xi^- \pi^+)\) should the run use?
    Normalizes \(\mathcal{B}(\Xi_c^0 \to \Lambda K^- \pi^+)\), \(\mathcal{B}_{\mathrm{NR}}(\Xi_c^0 \to
       \Xi^0 K^+ K^-)\), \(\mathcal{B}_{\mathrm{non}\!-\!\Omega^-}(\Xi_c^0 \to \Lambda K^+K^-)\).
  1  \((1.80\pm 0.50\pm 0.14)\times 10^{-2}\)  (Belle 2019, absolute value derived by the
     authors) [recommended]
  2  \((1.43\pm 0.27)\times 10^{-2}\)  (PDG 2026, PDG value)
     Enter my own value. Type a value and its uncertainty with the unit.
A2  Option 1.
\end{lstlisting}

\begin{lstlisting}[style=craftsdialogue]
Q3  Which value of \(\mathcal{B}(\Lambda_c^+ \to p K^- \pi^+)\) should the run use?
    Parent normalization channel. The same choice sets its absolute branching fraction within this decay mode.
  1  \((6.84\pm 0.24{}^{+0.21}_{-0.27})\times 10^{-2}\)  (Belle 2014, direct measurement)
  2  \(0.079\pm 0.015\pm 0.008\)  (Vacca 2017, combined 2011 and 2012 samples)
  3  \((6.61\pm 0.11\pm 0.12)\times 10^{-2}\)  (BESIII 2026, direct measurement) [recommended]
  4  \((5.84\pm 0.27\pm 0.23)\times 10^{-2}\)  (BESIII 2016, direct measurement)
  5  \((6.37\pm 0.21)\times 10^{-2}\)  (PDG 2026, PDG value)
     Enter my own value. Type a value and its uncertainty with the unit.
A3  Option 3 (BESIII 2026).
\end{lstlisting}

\par\noindent\begin{minipage}{\linewidth}
\begin{lstlisting}[style=craftsdialogue]
Q4  Which value of \(\mathcal{B}(\Xi_c^+ \to \Xi^- \pi^+ \pi^+)\) should the run use?
    Parent normalization channel. The same choice sets its absolute branching fraction within this decay mode.
  1  \((2.86\pm 1.21\pm 0.38)\times 10^{-2}\)  (Belle 2019, absolute value derived by the
     authors) [recommended]
  2  \((2.9\pm 1.3)\times 10^{-2}\)  (PDG 2026, PDG value)
     Enter my own value. Type a value and its uncertainty with the unit.
A4  Option 1.
\end{lstlisting}
\end{minipage}\par

The selected normalizations are the BESIII $\Lambda_c^+$ branching fractions~\cite{BESIII:2026qbp} and the Belle $\Xi_c^{0,+}$ branching fractions~\cite{Belle:2018kzz,Belle:2019bgi}. The alternative normalizations in Q1--Q4 come from earlier measurements~\cite{Belle:2013jfq,BESIII:2015bjk,Vacca:2017thesis} and the PDG listings~\cite{ParticleDataGroup:2026mpi}. Statistical and systematic uncertainties are shown separately when available. In Q2, $\mathrm{NR}$ denotes the nonresonant contribution and $\mathrm{non}\!-\!\Omega^-$ denotes exclusion of the intermediate $\Omega^-$ contribution. Each external normalization is used consistently for all of its numerators. A ratio with both channels in the same decay mode can be evaluated directly.

For example, Belle measured $\mathcal{B}(\Lambda_c^+\to pK_S^0K_S^0)/\allowbreak\mathcal{B}(\Lambda_c^+\to pK_S^0)=(1.48\pm0.08\pm0.04)\times10^{-2}$~\cite{Belle:2022pwd}. With the BESIII reference selected in Q1~\cite{BESIII:2026qbp}, this gives $(2.51\pm0.14\pm0.07\pm0.05\pm0.07)\times10^{-4}$ for the absolute branching fraction in the numerator. The first two uncertainties come from the measured ratio and the last two from the normalization. The same BESIII reference normalizes $\Lambda_c^+\to p\eta K_S^0$. Its uncertainty contributes $1.37\times10^{-9}$ to the covariance of the two absolute branching fractions, corresponding to a correlation coefficient of $0.27$ if the Belle ratio errors are independent. In this fit we treat the experimental errors on distinct measurements as independent, both within and across decay channels. The shared normalization uncertainty enters each branching-fraction error separately, here and for the $\Xi_c^0\to\Xi^-\pi^+$ reference in Q2.

\begin{table*}[tp]
\caption{\label{tab:app-inputs}
Numerical inputs for the tree fit in the $SU(3)_F$ limit with $\lambda_b^{(c)}=0$ and real amplitudes. Quoted uncertainties are from the PDG~\cite{ParticleDataGroup:2026mpi}. $m$ and $\tau$ denote masses and lifetimes. The angles $\theta_{ij}$ and phase $\delta$ specify the standard CKM parametrization. The pseudoscalar mixing angle is $\theta_P$. The fit holds these inputs at their central values.}
\begin{ruledtabular}
\begin{tabular}{lclc}
Quantity & Adopted value & Quantity & Adopted value\\
\hline
$m_{\Lambda_c^+}/\mathrm{GeV}$ & $2.28646\pm0.00014$ & $m_{n}/\mathrm{GeV}$ & $0.93956542194\pm0.00000000048$\\
$m_{\Xi_c^+}/\mathrm{GeV}$ & $2.46779\pm0.00015$ & $m_{\pi^-}/\mathrm{GeV}$ & $0.13957039\pm0.00000018$\\
$m_{\Xi_c^0}/\mathrm{GeV}$ & $2.47050{}^{+0.00025}_{-0.00026}$ & $m_{\pi^+}/\mathrm{GeV}$ & $0.13957039\pm0.00000018$\\
$m_{K_L^0}/\mathrm{GeV}$ & $0.497611\pm0.000013$ & $m_{\pi^0}/\mathrm{GeV}$ & $0.13497683\pm0.00000049$\\
$m_{K_S^0}/\mathrm{GeV}$ & $0.497611\pm0.000013$ & $m_{p}/\mathrm{GeV}$ & $0.93827208943\pm0.00000000029$\\
$m_{K^-}/\mathrm{GeV}$ & $0.493677\pm0.000015$ & $\tau_{\Lambda_c^+}/\mathrm{ps}$ & $0.20265\pm0.00096$\\
$m_{K^+}/\mathrm{GeV}$ & $0.493677\pm0.000015$ & $\tau_{\Xi_c^+}/\mathrm{ps}$ & $0.4531\pm0.0048$\\
$m_{\Lambda}/\mathrm{GeV}$ & $1.1156831\pm0.0000064$ & $\tau_{\Xi_c^0}/\mathrm{ps}$ & $0.1500\pm0.0017$\\
$m_{\Sigma^-}/\mathrm{GeV}$ & $1.197449\pm0.000029$ & $\sin\theta_{12}$ & $0.22517\pm0.00068$\\
$m_{\Sigma^+}/\mathrm{GeV}$ & $1.189370\pm0.000070$ & $\sin\theta_{13}$ & $0.003763{}^{+0.000088}_{-0.000083}$\\
$m_{\Sigma^0}/\mathrm{GeV}$ & $1.192642\pm0.000024$ & $\sin\theta_{23}$ & $0.04189{}^{+0.00081}_{-0.00069}$\\
$m_{\Xi^-}/\mathrm{GeV}$ & $1.321711\pm0.000067$ & $\delta/\mathrm{rad}$ & $1.154\pm0.025$\\
$m_{\Xi^0}/\mathrm{GeV}$ & $1.31486\pm0.00020$ & $\theta_P/\mathrm{deg}$ & $-11.3$\\
$m_{\eta}/\mathrm{GeV}$ & $0.547862\pm0.000017$ & $|\epsilon_K|$ & $0.002229\pm0.000012$\\
$m_{\eta'}/\mathrm{GeV}$ & $0.957784\pm0.000063$ & $\arg(\epsilon_K)/\mathrm{deg}$ & $43.516\pm0.045$\\
\end{tabular}
\end{ruledtabular}
\end{table*}

\begin{table*}[tp]
\caption{\label{tab:app-options}
Fit options for $\Bc\to\Bn PP$ with real reduced amplitudes. The tree contribution consists of the loop-free current--current contractions. The order is the highest power of the octet mass spurion in the amplitude. The fit uses $\lambda_b^{(c)}=0$, zeroth-order flavor amplitudes, physical masses in phase space and independent real reduced amplitudes for the two recoil waves. The nominal number of degrees of freedom $\nu$ equals the number of point measurements minus the number of real fit parameters. Only the option in bold has $\nu>0$.}
\begin{ruledtabular}
\begin{tabular}{lcccccc}
Contributions & Order & Sources & Diagrams & Real fit parameters & Point measurements & $\nu$\\
\hline
Tree, $\lambda_b^{(c)}=0$ \textbf{(fit)} & \textbf{0} & 2 & 16 & \textbf{34} & 49 & 15\\
Tree, $\lambda_b^{(c)}=0$ & 1 & 2 & 16 & 156 & 49 & $-107$\\
Tree & 0 & 2 & 16 & 52 & 49 & $-3$\\
Tree & 1 & 2 & 16 & 222 & 49 & $-173$\\
Tree and loops & 0 & 10 & 32 & 80 & 49 & $-31$\\
Tree and loops & 1 & 10 & 32 & 286 & 49 & $-237$\\
\end{tabular}
\end{ruledtabular}
\end{table*}

\textit{Module 11.} The CKM angles and weak phase are taken from the 2026 PDG fit~\cite{ParticleDataGroup:2026mpi}. In the pseudoscalar convention $\eta=\cos\theta_P\,\eta_8-\sin\theta_P\,\eta_1$, the orthogonal state is $\eta'=\sin\theta_P\,\eta_8+\cos\theta_P\,\eta_1$. The PDG quark-model review gives $\theta_P=-11.3^\circ$ and $-24.5^\circ$ for the quadratic and linear mass prescriptions, respectively. In Q6 the decay amplitude $A$ has a term $A^{(0)}$ in the $SU(3)_F$ limit and a correction $A^{(1)}$ from one mass-octet insertion. Q9 lists two conflicting statistical uncertainties quoted by BESIII for the same inclusive $\Lambda_c^+\to\Lambda K_S^0\pi^+$ branching fraction~\cite{BESIII:2024xny}.
\par\noindent\begin{minipage}{\linewidth}
\begin{lstlisting}[style=craftsdialogue]
Q5  Which contributions should enter the fit?
  1  Tree only: loop-free \(T\) contractions of \(O_\pm^{(1)}\), with \(\lambda_b^{(c)}=0\).
  2  Tree only: the same contractions, with full CKM factors.
  3  All compiled \(Q_1\)--\(Q_{10}\) sources, with tree and loop contractions.
  4  Specify operator sources and/or topology classes and a CKM approximation.
A5  Option 1.
\end{lstlisting}
\end{minipage}\par
\par\noindent\begin{minipage}{\linewidth}
\begin{lstlisting}[style=craftsdialogue]
Q6  Which treatment of \(SU(3)_F\) breaking should the fit use?
  1  \(SU(3)_F\) limit; retain physical masses.
  2  One spurion insertion: \(A=A^{(0)}+A^{(1)}\).
A6  Option 1.
\end{lstlisting}
\end{minipage}\par
\par\noindent\begin{minipage}{\linewidth}
\begin{lstlisting}[style=craftsdialogue]
Q7  Should the reduced \(SU(3)_F\) amplitudes be complex or real?
  1  Complex, with relative strong phases: \(2N-1\) real fit parameters.
  2  Real, with no relative strong phases considered: \(N\) real fit parameters.
A7  Option 2.
\end{lstlisting}
\end{minipage}\par
\par\noindent\begin{minipage}{\linewidth}
\begin{lstlisting}[style=craftsdialogue]
Q8  Which numerical inputs should the fit use?
  1  Keep the 30 PDG defaults.
  2  Enter my own value for named inputs, with uncertainty and unit.
A8  Option 1.
\end{lstlisting}
\end{minipage}\par
\par\noindent\begin{minipage}{\linewidth}
\begin{lstlisting}[style=craftsdialogue]
Q9  Which BESIII value of \(\mathcal{B}(\Lambda_c^+\to\Lambda K_S^0\pi^+)\) should enter the fit?
  1  \((1.73\pm 0.26\pm 0.10)\times 10^{-3}\), final inclusive result (Table VI).
  2  \((1.73\pm 0.27\pm 0.10)\times 10^{-3}\), inclusive result in the abstract. The nominal row of Table III quotes the same statistical uncertainty.
A9  Option 1.
\end{lstlisting}
\end{minipage}\par
Table~\ref{tab:app-inputs} gives the numerical inputs accepted in Q8. The fit adopts option~1 of Q9, the inclusive branching fraction $(1.73\pm0.26\pm0.10)\times10^{-3}$ reported by BESIII in Section~VI and Table~VI~\cite{BESIII:2024xny}.

Table~\ref{tab:app-options} compares six fit options for the same 49 point measurements. The selected loop-free tree option in the $SU(3)_F$ limit has 34 real fit parameters for the two recoil waves. Each remaining option has at least 52. The spin amplitude in the aligned frame also fixes $\bar\alpha_x=\bar\alpha_y=0$, so the fit uses the polarization components that depend on the reduced amplitudes.

\subsection{Minimal Hamiltonian and channel amplitudes}

With $\lambda_b^{(c)}=0$, the tree tensor of Eq.~\eqref{eq:app-weak-components} is traceless. Its antisextet and $\mathbf{15}$ projections are

\begin{equation}
\begin{aligned}
 \widehat H(\overline{\mathbf{6}})^{ij}{}_{k}
    &=\tfrac12\bigl(H^{ij}{}_{k}-H^{ji}{}_{k}\bigr)\\
 H(\mathbf{15})^{ij}{}_{k}
    &=\tfrac12\bigl(H^{ij}{}_{k}+H^{ji}{}_{k}\bigr).
\end{aligned}
\label{eq:app-tree-projections}
\end{equation}

The two $P^{\mathrm T}$ factors refer to the ordered pseudoscalar nonets of Eq.~\eqref{eq:app-fields}, with $\text{Tr}[P^{\mathrm T}]=\sqrt{3}\,\eta_1$. For each baryon recoil wave, Module~11 gives ten antisextet and seven $\mathbf{15}$ coefficients. For the $S$~wave the Hamiltonian is
\begin{widetext}
\begingroup\allowdisplaybreaks[2]
\setlength{\jot}{2pt}
\medmuskip=2mu\relax \thinmuskip=1.5mu\relax
\begin{align}
 &\mathcal H_{\rm eff}^{(S)}=\label{eq:app-heff}\\*
 &b_{1}^{S}\,(\mathbf B_n^{\rm T})^{i}_{j}(P^{\rm T})^{k}_{k}(P^{\rm T})^{j}_{l}\widehat H(\overline{\mathbf 6})^{lm}_{i}(\mathbf B_c)_{m}+b_{2}^{S}\big((\mathbf B_n^{\rm T})^{i}_{j}(P^{\rm T})^{k}_{l}(P^{\rm T})^{j}_{k}\widehat H(\overline{\mathbf 6})^{lm}_{i}(\mathbf B_c)_{m}+(\mathbf B_n^{\rm T})^{i}_{j}(P^{\rm T})^{j}_{k}(P^{\rm T})^{l}_{i}\widehat H(\overline{\mathbf 6})^{km}_{l}(\mathbf B_c)_{m}\notag\\*
 &-(\mathbf B_n^{\rm T})^{i}_{j}(P^{\rm T})^{k}_{k}(P^{\rm T})^{l}_{i}\widehat H(\overline{\mathbf 6})^{jm}_{l}(\mathbf B_c)_{m}-(\mathbf B_n^{\rm T})^{i}_{j}(P^{\rm T})^{j}_{k}(P^{\rm T})^{l}_{l}\widehat H(\overline{\mathbf 6})^{km}_{i}(\mathbf B_c)_{m}+(\mathbf B_n^{\rm T})^{i}_{j}(P^{\rm T})^{k}_{k}(P^{\rm T})^{l}_{l}\widehat H(\overline{\mathbf 6})^{jm}_{i}(\mathbf B_c)_{m}\big)\notag\\
 &+b_{3}^{S}\big((\mathbf B_n^{\rm T})^{i}_{j}(P^{\rm T})^{k}_{l}(P^{\rm T})^{j}_{m}\widehat H(\overline{\mathbf 6})^{lm}_{i}(\mathbf B_c)_{k}+(\mathbf B_n^{\rm T})^{i}_{j}(P^{\rm T})^{j}_{k}(P^{\rm T})^{l}_{i}\widehat H(\overline{\mathbf 6})^{km}_{l}(\mathbf B_c)_{m}-(\mathbf B_n^{\rm T})^{i}_{j}(P^{\rm T})^{k}_{k}(P^{\rm T})^{l}_{i}\widehat H(\overline{\mathbf 6})^{jm}_{l}(\mathbf B_c)_{m}\notag\\*
 &-(\mathbf B_n^{\rm T})^{i}_{j}(P^{\rm T})^{j}_{k}(P^{\rm T})^{l}_{l}\widehat H(\overline{\mathbf 6})^{km}_{i}(\mathbf B_c)_{m}+(\mathbf B_n^{\rm T})^{i}_{j}(P^{\rm T})^{k}_{k}(P^{\rm T})^{l}_{l}\widehat H(\overline{\mathbf 6})^{jm}_{i}(\mathbf B_c)_{m}\big)+b_{4}^{S}\big((\mathbf B_n^{\rm T})^{i}_{j}(P^{\rm T})^{j}_{i}(P^{\rm T})^{k}_{l}\widehat H(\overline{\mathbf 6})^{lm}_{k}(\mathbf B_c)_{m}\notag\\*
 &-(\mathbf B_n^{\rm T})^{i}_{j}(P^{\rm T})^{j}_{k}(P^{\rm T})^{k}_{l}\widehat H(\overline{\mathbf 6})^{lm}_{i}(\mathbf B_c)_{m}\big)+b_{5}^{S}\big((\mathbf B_n^{\rm T})^{i}_{j}(P^{\rm T})^{k}_{i}(P^{\rm T})^{l}_{k}\widehat H(\overline{\mathbf 6})^{jm}_{l}(\mathbf B_c)_{m}+(\mathbf B_n^{\rm T})^{i}_{j}(P^{\rm T})^{k}_{i}(P^{\rm T})^{l}_{m}\widehat H(\overline{\mathbf 6})^{jm}_{k}(\mathbf B_c)_{l}\notag\\*
 &-(\mathbf B_n^{\rm T})^{i}_{j}(P^{\rm T})^{k}_{l}(P^{\rm T})^{l}_{m}\widehat H(\overline{\mathbf 6})^{jm}_{i}(\mathbf B_c)_{k}-(\mathbf B_n^{\rm T})^{i}_{j}(P^{\rm T})^{j}_{k}(P^{\rm T})^{k}_{l}\widehat H(\overline{\mathbf 6})^{lm}_{i}(\mathbf B_c)_{m}\big)+b_{6}^{S}\,(\mathbf B_n^{\rm T})^{i}_{j}(P^{\rm T})^{k}_{i}(P^{\rm T})^{j}_{l}\widehat H(\overline{\mathbf 6})^{lm}_{k}(\mathbf B_c)_{m}\notag\\
 &+b_{7}^{S}\,(\mathbf B_n^{\rm T})^{i}_{j}(P^{\rm T})^{k}_{i}(P^{\rm T})^{l}_{l}\widehat H(\overline{\mathbf 6})^{jm}_{k}(\mathbf B_c)_{m}+b_{8}^{S}\,(\mathbf B_n^{\rm T})^{i}_{j}(P^{\rm T})^{k}_{l}(P^{\rm T})^{j}_{i}\widehat H(\overline{\mathbf 6})^{lm}_{k}(\mathbf B_c)_{m}+b_{9}^{S}\,(\mathbf B_n^{\rm T})^{i}_{j}(P^{\rm T})^{k}_{l}(P^{\rm T})^{l}_{i}\widehat H(\overline{\mathbf 6})^{jm}_{k}(\mathbf B_c)_{m}\notag\\
 &+b_{10}^{S}\,(\mathbf B_n^{\rm T})^{i}_{j}(P^{\rm T})^{k}_{l}(P^{\rm T})^{m}_{i}\widehat H(\overline{\mathbf 6})^{jl}_{k}(\mathbf B_c)_{m}+b_{11}^{S}\big((\mathbf B_n^{\rm T})^{i}_{j}(P^{\rm T})^{j}_{i}(P^{\rm T})^{k}_{l}H(\mathbf{15})^{lm}_{k}(\mathbf B_c)_{m}-(\mathbf B_n^{\rm T})^{i}_{j}(P^{\rm T})^{k}_{i}(P^{\rm T})^{l}_{m}H(\mathbf{15})^{jm}_{l}(\mathbf B_c)_{k}\notag\\*
 &-(\mathbf B_n^{\rm T})^{i}_{j}(P^{\rm T})^{j}_{k}(P^{\rm T})^{k}_{l}H(\mathbf{15})^{lm}_{i}(\mathbf B_c)_{m}+(\mathbf B_n^{\rm T})^{i}_{j}(P^{\rm T})^{k}_{k}(P^{\rm T})^{j}_{l}H(\mathbf{15})^{lm}_{i}(\mathbf B_c)_{m}-(\mathbf B_n^{\rm T})^{i}_{j}(P^{\rm T})^{k}_{k}(P^{\rm T})^{l}_{m}H(\mathbf{15})^{jm}_{i}(\mathbf B_c)_{l}\notag\\*
 &+(\mathbf B_n^{\rm T})^{i}_{j}(P^{\rm T})^{k}_{l}(P^{\rm T})^{l}_{m}H(\mathbf{15})^{jm}_{i}(\mathbf B_c)_{k}+(\mathbf B_n^{\rm T})^{i}_{j}(P^{\rm T})^{k}_{k}(P^{\rm T})^{l}_{m}H(\mathbf{15})^{jm}_{l}(\mathbf B_c)_{i}-(\mathbf B_n^{\rm T})^{i}_{j}(P^{\rm T})^{j}_{k}(P^{\rm T})^{l}_{i}H(\mathbf{15})^{km}_{l}(\mathbf B_c)_{m}\notag\\*
 &+(\mathbf B_n^{\rm T})^{i}_{j}(P^{\rm T})^{k}_{l}(P^{\rm T})^{m}_{i}H(\mathbf{15})^{jl}_{m}(\mathbf B_c)_{k}+(\mathbf B_n^{\rm T})^{i}_{j}(P^{\rm T})^{j}_{k}(P^{\rm T})^{l}_{l}H(\mathbf{15})^{km}_{i}(\mathbf B_c)_{m}-(\mathbf B_n^{\rm T})^{i}_{j}(P^{\rm T})^{k}_{l}(P^{\rm T})^{j}_{k}H(\mathbf{15})^{lm}_{i}(\mathbf B_c)_{m}\notag\\*
 &+(\mathbf B_n^{\rm T})^{i}_{j}(P^{\rm T})^{k}_{l}(P^{\rm T})^{m}_{k}H(\mathbf{15})^{jl}_{i}(\mathbf B_c)_{m}-(\mathbf B_n^{\rm T})^{i}_{j}(P^{\rm T})^{k}_{l}(P^{\rm T})^{m}_{m}H(\mathbf{15})^{jl}_{i}(\mathbf B_c)_{k}-(\mathbf B_n^{\rm T})^{i}_{j}(P^{\rm T})^{k}_{l}(P^{\rm T})^{m}_{k}H(\mathbf{15})^{jl}_{m}(\mathbf B_c)_{i}\big)\notag\\
 &+b_{12}^{S}\big((\mathbf B_n^{\rm T})^{i}_{j}(P^{\rm T})^{j}_{k}(P^{\rm T})^{l}_{m}H(\mathbf{15})^{km}_{i}(\mathbf B_c)_{l}-(\mathbf B_n^{\rm T})^{i}_{j}(P^{\rm T})^{k}_{l}(P^{\rm T})^{j}_{m}H(\mathbf{15})^{lm}_{i}(\mathbf B_c)_{k}-(\mathbf B_n^{\rm T})^{i}_{j}(P^{\rm T})^{j}_{k}(P^{\rm T})^{l}_{m}H(\mathbf{15})^{km}_{l}(\mathbf B_c)_{i}\notag\\*
 &+(\mathbf B_n^{\rm T})^{i}_{j}(P^{\rm T})^{j}_{k}(P^{\rm T})^{l}_{i}H(\mathbf{15})^{km}_{l}(\mathbf B_c)_{m}-(\mathbf B_n^{\rm T})^{i}_{j}(P^{\rm T})^{k}_{l}(P^{\rm T})^{m}_{i}H(\mathbf{15})^{jl}_{m}(\mathbf B_c)_{k}-(\mathbf B_n^{\rm T})^{i}_{j}(P^{\rm T})^{j}_{k}(P^{\rm T})^{l}_{l}H(\mathbf{15})^{km}_{i}(\mathbf B_c)_{m}\notag\\*
 &+(\mathbf B_n^{\rm T})^{i}_{j}(P^{\rm T})^{k}_{l}(P^{\rm T})^{j}_{k}H(\mathbf{15})^{lm}_{i}(\mathbf B_c)_{m}-(\mathbf B_n^{\rm T})^{i}_{j}(P^{\rm T})^{k}_{l}(P^{\rm T})^{m}_{k}H(\mathbf{15})^{jl}_{i}(\mathbf B_c)_{m}+(\mathbf B_n^{\rm T})^{i}_{j}(P^{\rm T})^{k}_{l}(P^{\rm T})^{m}_{m}H(\mathbf{15})^{jl}_{i}(\mathbf B_c)_{k}\notag\\*
 &+(\mathbf B_n^{\rm T})^{i}_{j}(P^{\rm T})^{k}_{l}(P^{\rm T})^{m}_{k}H(\mathbf{15})^{jl}_{m}(\mathbf B_c)_{i}\big)+b_{13}^{S}\,(\mathbf B_n^{\rm T})^{i}_{j}(P^{\rm T})^{k}_{i}(P^{\rm T})^{j}_{l}H(\mathbf{15})^{lm}_{k}(\mathbf B_c)_{m}+b_{14}^{S}\,(\mathbf B_n^{\rm T})^{i}_{j}(P^{\rm T})^{k}_{l}(P^{\rm T})^{j}_{m}H(\mathbf{15})^{lm}_{k}(\mathbf B_c)_{i}\notag\\
 &+b_{15}^{S}\,(\mathbf B_n^{\rm T})^{i}_{j}(P^{\rm T})^{k}_{l}(P^{\rm T})^{j}_{i}H(\mathbf{15})^{lm}_{k}(\mathbf B_c)_{m}+b_{16}^{S}\,(\mathbf B_n^{\rm T})^{i}_{j}(P^{\rm T})^{k}_{l}(P^{\rm T})^{m}_{i}H(\mathbf{15})^{jl}_{k}(\mathbf B_c)_{m}+b_{17}^{S}\,(\mathbf B_n^{\rm T})^{i}_{j}(P^{\rm T})^{k}_{i}(P^{\rm T})^{l}_{m}H(\mathbf{15})^{jm}_{k}(\mathbf B_c)_{l}.\notag
\end{align}
\endgroup
\end{widetext}

For the $P$~wave, replace $b_i^S$ by $b_i^P$. The first two terms multiplying $b_{12}^S$ cancel after the exchange-even projection. The fit uses the TDA coefficients $a_i^w$. In the notation of Eq.~\eqref{eq:app-wick}, the ordered Wick columns for $a_1^w,\ldots,a_{10}^w$ and $a_{11}^w,\ldots,a_{17}^w$ are, respectively,
\begin{equation}\begin{aligned}
\overline{\mathbf{6}}:\ &\bigl(\mathcal{T}_1^{(\overline{\mathbf{6}})}[1],\mathcal{T}_2^{(\overline{\mathbf{6}})}[1],\mathcal{T}_3^{(\overline{\mathbf{6}})}[1],\mathcal{T}_4^{(\overline{\mathbf{6}})}[1],\mathcal{T}_6^{(\overline{\mathbf{6}})}[1],\\
 &\quad \mathcal{T}_{10}^{(\overline{\mathbf{6}})}[1],\mathcal{T}_{13}^{(\overline{\mathbf{6}})}[1],\mathcal{T}_2^{(\overline{\mathbf{6}})}[2],\mathcal{T}_3^{(\overline{\mathbf{6}})}[2],\mathcal{T}_6^{(\overline{\mathbf{6}})}[3]\bigr)\\
\mathbf{15}:\ &\bigl(\mathcal{T}_2^{(\mathbf{15})}[1],\mathcal{T}_3^{(\mathbf{15})}[1],\mathcal{T}_9^{(\mathbf{15})}[1],\mathcal{T}_{10}^{(\mathbf{15})}[1],\\
 &\quad \mathcal{T}_{11}^{(\mathbf{15})}[1],\mathcal{T}_2^{(\mathbf{15})}[2],\mathcal{T}_3^{(\mathbf{15})}[2]\bigr).
\end{aligned}\label{eq:app-pivots}\end{equation}
The remaining diagrams $\mathcal{T}_5,\mathcal{T}_7,\mathcal{T}_8,\mathcal{T}_{12},\mathcal{T}_{14},\mathcal{T}_{15},\mathcal{T}_{16}$ introduce no further independent coefficient. For either wave write $a^w$ and $b^w$ for the column vectors of the 17 coefficients just defined. The transformation is $a^w=R b^w$ with $R=\operatorname{diag}(R_{\overline{\mathbf{6}}},R_{\mathbf{15}})$. Its two blocks are
\begin{widetext}
\begin{equation}
R_{\overline{\mathbf{6}}}=\tfrac12\begin{pmatrix}-2&0&0&0&2&-2&0&2&2&0\\0&2&2&0&0&0&0&2&0&0\\0&0&0&0&0&0&0&-2&-2&0\\2&0&-2&0&0&2&0&0&0&0\\-2&-2&0&0&2&-2&0&0&2&2\\0&0&0&0&-1&0&-1&0&-1&0\\0&2&2&2&0&0&0&0&0&0\\2&0&-2&-2&0&0&0&0&0&0\\0&0&0&0&-2&0&-2&0&-2&-2\\0&2&2&0&-2&0&0&0&0&0\end{pmatrix},\qquad R_{\mathbf{15}}=\begin{pmatrix}-1&0&-1&0&0&0&0\\0&0&1&0&0&0&1\\1&-1&0&0&-1&0&0\\0&0&0&0&1&1&0\\0&0&-1&-1&-1&0&0\\0&0&0&0&0&-1&0\\0&0&0&0&0&0&-1\end{pmatrix}.
\label{eq:app-map}\end{equation}
\end{widetext}
The two determinants are $-1/2$ and $-1$, so $\det R=1/2$. For example, the coefficient of the antisextet orientation $\mathcal{T}_1^{(\overline{\mathbf{6}})}[1]$ is $a_1^w=-b_1^w+b_5^w-b_6^w+b_8^w+b_9^w$, and that of the $\mathbf{15}$ orientation $\mathcal{T}_2^{(\mathbf{15})}[1]$ is $a_{11}^w=-b_{11}^w-b_{13}^w$.

In the fitted basis the row of $F_{\mathrm{TDA}}$ for flavor-basis channel $f$ contains the signed coefficients with the common CKM factor removed. For either recoil wave the amplitude is
\begin{equation}
 \begin{aligned}
 \widehat{\mathcal{A}}^{\,w}(f)&=(F_{\mathrm{TDA}}a^w)_f\\
 &\ \times\begin{cases}
 V_{cs}^*V_{ud}       & \text{Cabibbo-favored}\\
 \lambda_{sd}^{(c)}  & \text{singly Cabibbo-suppressed}\\
 V_{cd}^*V_{us}      & \text{doubly Cabibbo-suppressed}
 \end{cases}.
 \end{aligned}
 \label{eq:app-all-channels}
\end{equation}
For example, Eq.~\eqref{eq:app-all-channels} gives
\begin{equation}
\begin{aligned}
&\widehat{\mathcal{A}}^{\,w}(\Lambda_c^+\to\Sigma^0\pi^+\pi^0) \\
 &\quad={V_{cs}^*V_{ud}\over2}\left(a_8^w-a_2^w-a_4^w-a_{11}^w-a_{13}^w\right).
\end{aligned}
\label{eq:app-amplitude}
\end{equation}

For each of the 234 flavor-basis channels, the IRA coefficients follow by inserting the external wave functions into Eq.~\eqref{eq:app-heff} and summing over the two meson assignments. Evaluating the Wick columns independently gives $F_{\mathrm{TDA}}R-F_{\mathrm{IRA}}=0$ in every entry after removal of the common CKM factor. After removing the common radical and integer factor in each nonzero row, a $17\times17$ minor of the primitive integer matrix has determinant $-46\,656$. Together with $\det R=1/2$ this establishes minimality and equivalence on the physical channels. Each of the two partial waves has its own 17 real fit parameters.

\subsection{Fit parameters, measurements and predictions}

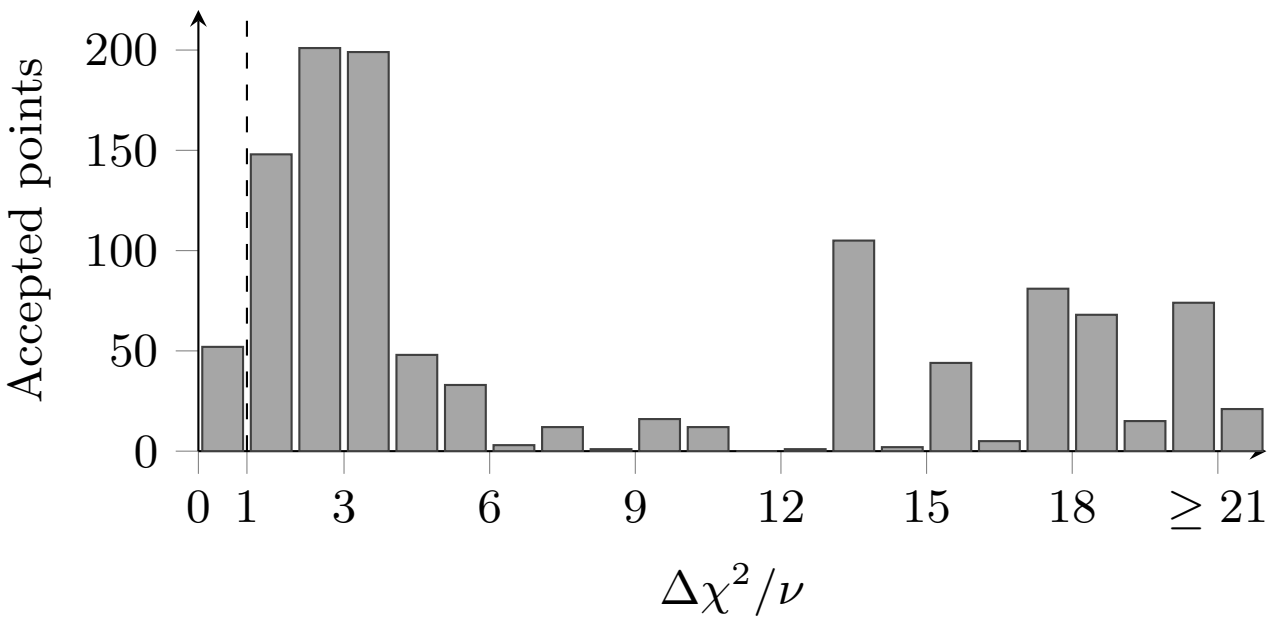
\begin{figure}[tb]\centering
\captionsetup{position=bottom,skip=3pt}
\vspace*{7pt}
\begin{tikzpicture}
\begin{axis}[width=\linewidth,height=4.5cm,xmin=0,xmax=22,ymin=0,ymax=220,
axis lines=left,scaled y ticks=false,xtick={0,1,3,6,9,12,15,18,21},xticklabels={0,1,3,6,9,12,15,18,$\geq21$},
ylabel={Accepted points},xlabel={$\Delta\chi^2/\nu$},tick align=outside]
\addplot+[ybar,mark=none,bar width=.84,bar shift=0pt,draw=black!75,fill=black!35] coordinates {(0.5,52) (1.5,148) (2.5,201) (3.5,199) (4.5,48) (5.5,33) (6.5,3) (7.5,12) (8.5,1) (9.5,16) (10.5,12) (11.5,0) (12.5,1) (13.5,105) (14.5,2) (15.5,44) (16.5,5) (17.5,81) (18.5,68) (19.5,15) (20.5,74) (21.5,21)};
\draw[dashed] (axis cs:1,0)--(axis cs:1,240);
\end{axis}
\end{tikzpicture}
\caption{Distribution of $\Delta\chi^2/\nu$ at the accepted points of the original scan, evaluated with the reciprocal kaon coefficients relative to the locally refitted minimum ($\nu=15$). The dashed line at one marks the comparison threshold. The last bin includes all values at or above 21.}
\label{fig:three-starts}
\end{figure}

\textit{Module 12.} The 49 point measurements comprise 30 absolute branching fractions, 17 ratios and two spin observables. The 34 real parameters give $\nu=15$. We re-evaluated the 10,000 saved parameter points with the reciprocal neutral-kaon coefficients and performed a local refit only from the selected start. This minimum has the lowest $\chi^2$ among the points satisfying the parent-width bound, including disjoint PDG two-body channels~\cite{ParticleDataGroup:2026mpi}, and all three experimental upper limits. This gives $\chi_{\min}^2=257.25$, or $\chi_{\min}^2/\nu=17.15$, with nominal fit probability $3.98\times10^{-46}$. Branching fractions and ratios contribute 257.145 and the two spin observables contribute 0.106. The selected real tree amplitudes in the $SU(3)_F$ limit give a poor simultaneous fit to the data. Of the 1,141 parameter points passing the width and upper-limit checks, 52 satisfy $\Delta\chi^2/\nu<1$ relative to the locally refitted minimum (Figure~\ref{fig:three-starts}).

The 49 point measurements involve 41 distinct physical channels after the denominators of ratios are included. After removing the common phase from each channel row, we find that the real and imaginary parts of the measured-channel coefficients together span 15 of the 17 directions in either recoil wave. In either recoil wave, two independent shifts of the reduced amplitudes therefore leave every measured channel amplitude unchanged. The measurements constrain bilinears of the remaining amplitudes. At the minimum the weighted residual Jacobian, with entries $(\mathbf{J})_{ij}=\partial[(y_i^{\mathrm{th}}(a)-y_i)/\sigma_i]/\partial a_j$, has rank 27 for the 47 branching fractions and ratios. The two polarization measurements probe interference in the same local subspace. Thus seven of the 34 real parameter directions are flat to first order, and the residual space orthogonal to the Jacobian image has dimension $49-27=22$.

At the selected minimum, 28 of the 34 parameter coordinates overlap the null space of the weighted residual Jacobian. The four parameter shifts that preserve every measured amplitude affect 22 of these coordinates. For the other six, the classification is based on the first-order test at this point. Table~\ref{tab:app-covariance} lists all 34 values at the selected minimum in the common-sign convention $a_{11}^S<0$. These 28 coordinates are marked \textit{unfixed}. The six amplitudes $a_{11}^{S,P}$, $a_{12}^{S,P}$ and $a_{17}^{S,P}$ are given with their local uncertainties and conditional covariance. The inverse of $\mathbf{J}^{\mathrm{T}}\mathbf{J}$ restricted to its nonzero singular subspace gives the local covariance, with singular values of $\mathbf{J}$ retained above $10^{-8}$ times its largest singular value. We report a derived observable only if its gradient at this minimum is orthogonal to all seven flat directions. Table~\ref{tab:app-predictions} gives the illustrative predictions at the locally refitted minimum.

Table~\ref{tab:app-fit-data} compares the measurements with their fitted values. Three ratios dominate $\chi^2$. The $\Lambda_c^+\to\Sigma^0\pi^+\pi^0$ ratio to $pK^-\pi^+$ contributes 99.13, the $\Lambda$-excluded $pK^+\pi^-$ ratio to the same channel contributes 44.94, and the $\Xi_c^+\to\Xi^0\pi^+\pi^0$ ratio to $\Xi^-\pi^+\pi^+$ contributes 29.22. Together these three ratios account for more than two thirds of $\chi_{\min}^2$.
\onecolumngrid
\begin{table*}[!htbp]
\caption{\label{tab:app-covariance}
The upper panel gives all 34 reduced amplitudes at the selected $\Bc\to\Bn PP$ minimum with $a_{11}^S<0$. The label \textit{unfixed} marks a coordinate that overlaps a null direction of the residual Jacobian at this minimum. The lower panel gives the conditional covariance matrix for the six locally determined amplitudes. The values and matrix refer to $10^3a_i^S$ and $10^3\,\mathrm{GeV}\,a_i^P$ and are dimensionless.}
\begin{ruledtabular}
\begin{tabular}{ccccccc}
$i$ & $10^3a_i^S$ & $10^3\,\mathrm{GeV}\,a_i^P$ & & $i$ & $10^3a_i^S$ & $10^3\,\mathrm{GeV}\,a_i^P$\\
\hline
1 & $-1.19$ (unfixed) & $2.38$ (unfixed) &  & 10 & $-0.64$ (unfixed) & $-1.41$ (unfixed)\\
2 & $-0.87$ (unfixed) & $1.17$ (unfixed) &  & 11 & $-2.24\pm0.34$ & $1.69\pm0.56$\\
3 & $-1.46$ (unfixed) & $0.69$ (unfixed) &  & 12 & $2.15\pm0.30$ & $0.22\pm0.46$\\
4 & $1.88$ (unfixed) & $-1.52$ (unfixed) &  & 13 & $1.50$ (unfixed) & $-1.67$ (unfixed)\\
5 & $0.95$ (unfixed) & $-0.18$ (unfixed) &  & 14 & $-0.77$ (unfixed) & $-0.39$ (unfixed)\\
6 & $3.08$ (unfixed) & $9.11$ (unfixed) &  & 15 & $-0.61$ (unfixed) & $2.50$ (unfixed)\\
7 & $-0.15$ (unfixed) & $0.49$ (unfixed) &  & 16 & $6.08$ (unfixed) & $9.54$ (unfixed)\\
8 & $0.47$ (unfixed) & $1.51$ (unfixed) &  & 17 & $-1.01\pm0.16$ & $-3.34\pm0.51$\\
9 & $8.47$ (unfixed) & $12.50$ (unfixed) &  &  &  & \\
\hline
Covariance & $a_{11}^{S}$ & $a_{12}^{S}$ & $a_{17}^{S}$ & $a_{11}^{P}$ & $a_{12}^{P}$ & $a_{17}^{P}$\\
\hline
$a_{11}^{S}$ & $0.1184$ & $-0.0972$ & $-0.0142$ & $0.0428$ & $-0.0278$ & $0.0270$\\
$a_{12}^{S}$ & $-0.0972$ & $0.0895$ & $0.0018$ & $-0.0135$ & $0.0137$ & $-0.0145$\\
$a_{17}^{S}$ & $-0.0142$ & $0.0018$ & $0.0251$ & $-0.0229$ & $0.0133$ & $-0.0116$\\
$a_{11}^{P}$ & $0.0428$ & $-0.0135$ & $-0.0229$ & $0.3170$ & $-0.1636$ & $-0.0726$\\
$a_{12}^{P}$ & $-0.0278$ & $0.0137$ & $0.0133$ & $-0.1636$ & $0.2076$ & $-0.0945$\\
$a_{17}^{P}$ & $0.0270$ & $-0.0145$ & $-0.0116$ & $-0.0726$ & $-0.0945$ & $0.2617$\\
\end{tabular}
\end{ruledtabular}
\end{table*}

\begin{table*}[!htbp]
\caption{\label{tab:app-fit-data}
The 49 measurements and three upper limits in the $\Bc\to\Bn PP$ analysis. In a branching fraction the subscript $\mathrm{non}$ followed by a particle name denotes exclusion of that intermediate state, and $\mathrm{NR}$ denotes a nonresonant component. The measured values cite the data source and, where applicable, the normalization source. For a point measurement the pull is $[y_i^{\mathrm{th}}(a)-y_i]/\sigma_i$ at the selected minimum, with $\sigma_i$ from Eq.~\eqref{eq:objective}. All upper limits are at the 90\% confidence level.}
\begin{ruledtabular}
\begin{tabular}{rlllr}
No. & Observables & Measured & Fitted & Pull\\
\hline
1 & $\mathcal{B}_{\mathrm{non}\!-\!\Sigma^+}(\Lambda_c^+\to p\,K_L^0\,\pi^0)$ & $(2.02\pm 0.13\pm 0.05)\times 10^{-2}$~\cite{BESIII:2024sfz} & $(1.989\pm0.052)\times10^{-2}$ & $-0.22$\\
2 & $\mathcal{B}(\Lambda_c^+\to p\,K_S^0\,K_S^0)$ & $(2.51\pm 0.14\pm 0.07\pm 0.05\pm 0.07)\times 10^{-4}$~\cite{Belle:2022pwd,BESIII:2026qbp} & $(2.50\pm0.18)\times10^{-4}$ & $-0.05$\\
3 & $\mathcal{B}(\Lambda_c^+\to \Lambda\,K^+\,K_S^0)$ & $(3.04\pm 0.30\pm 0.16)\times 10^{-3}$~\cite{BESIII:2024xny} & $(2.64\pm0.30)\times10^{-3}$ & $-1.17$\\
4 & $\mathcal{B}(\Lambda_c^+\to \Sigma^0\,K^+\,K_S^0)$ & $(0.35\pm 0.16\pm 0.04)\times 10^{-3}$~\cite{BESIII:2026vjj} & $(0.48\pm0.15)\times10^{-3}$ & $+0.81$\\
5 & $\mathcal{B}(\Lambda_c^+\to n\,K^+\,K_S^0)$ & $(3.9{}^{+1.7}_{-1.4}\pm 0.3)\times 10^{-4}$~\cite{BESIII:2023pia} & $(7.3\pm1.4)\times10^{-4}$ & $+1.97$\\
6 & $\mathcal{B}(\Lambda_c^+\to \Lambda\,K_S^0\,\pi^+)$ & $(1.73\pm 0.26\pm 0.10)\times 10^{-3}$~\cite{BESIII:2024xny} & $(1.55\pm0.26)\times10^{-3}$ & $-0.64$\\
7 & $\mathcal{B}(\Lambda_c^+\to \Sigma^0\,K_S^0\,\pi^+)$ & $(0.58\pm 0.14\pm 0.04)\times 10^{-3}$~\cite{BESIII:2026vjj} & $(0.68\pm0.14)\times10^{-3}$ & $+0.68$\\
8 & $\mathcal{B}(\Lambda_c^+\to \Xi^0\,K_S^0\,\pi^+)$ & $(3.70\pm 0.60\pm 0.21)\times 10^{-3}$~\cite{BESIII:2025rda} & $(3.37\pm0.57)\times10^{-3}$ & $-0.52$\\
9 & $\mathcal{B}(\Lambda_c^+\to p\,\eta\,K_S^0)$ & $(4.63\pm 0.10\pm 0.22\pm 0.09\pm 0.13)\times 10^{-3}$~\cite{Belle:2022pwd,BESIII:2026qbp} & $(4.63\pm0.29)\times10^{-3}$ & $+0.00$\\
10 & $\mathcal{B}(\Lambda_c^+\to n\,K_S^0\,\pi^+)$ & $(1.86\pm 0.08\pm 0.04)\times 10^{-2}$~\cite{BESIII:2023pia} & $(1.856\pm0.086)\times10^{-2}$ & $-0.05$\\
11 & $\mathcal{B}_{\mathrm{non}\!-\!\Sigma^+}(\Lambda_c^+\to p\,K_S^0\,\pi^0)$ & $(2.186\pm 0.057\pm 0.048)\times 10^{-2}$~\cite{BESIII:2026qbp} & $(2.191\pm0.050)\times10^{-2}$ & $+0.07$\\
12 & $\dfrac{\mathcal{B}(\Lambda_c^+\to p\,K_S^0\,\pi^0)}{\mathcal{B}(\Lambda_c^+\to p\,K^-\,\pi^+)}$ & $0.339\pm 0.002\pm 0.009$~\cite{Belle:2025voy} & $0.3400\pm0.0074$ & $+0.11$\\
13 & $\dfrac{\mathcal{B}_{\mathrm{non}\!-\!\phi}(\Lambda_c^+\to \Sigma^+\,K^+\,K^-)}{\mathcal{B}_{\mathrm{non}\!-\!K_S^0}(\Lambda_c^+\to \Sigma^+\,\pi^+\,\pi^-)}$ & $(4.38\pm 0.79\pm 0.21)\times 10^{-2}$~\cite{BESIII:2023rky} & $(1.29\pm0.17)\times10^{-2}$ & $-3.78$\\
14 & $\dfrac{\mathcal{B}_{\mathrm{non}\!-\!\phi}(\Lambda_c^+\to p\,K^+\,K^-)}{\mathcal{B}(\Lambda_c^+\to p\,K^-\,\pi^+)}$ & $(9.36\pm 2.22\pm 0.71)\times 10^{-3}$~\cite{BESIII:2016ozn} & $(8.9\pm1.4)\times10^{-3}$ & $-0.18$\\
15 & $\bar\alpha_{z}(\Lambda_c^+\to p\,K^-\,\pi^+)$ & $(-27.80\pm 2.37\pm 4.04)\times 10^{-2}$~\cite{LHCb:2023crj} & $(-26.3\pm4.6)\times10^{-2}$ & $+0.33$\\
16 & $\mathcal{B}(\Lambda_c^+\to p\,K^-\,\pi^+)$ & $(6.61\pm 0.11\pm 0.12)\times 10^{-2}$~\cite{BESIII:2026qbp} & $(6.44\pm0.12)\times10^{-2}$ & $-1.02$\\
17 & $\mathcal{B}(\Lambda_c^+\to \Lambda\,K^+\,\eta)$ & $(6.20\pm 0.25\pm 0.31\pm 0.30)\times 10^{-4}$~\cite{Belle-II:2026min} & $(6.20\pm0.50)\times10^{-4}$ & $+0.00$\\
\end{tabular}
\end{ruledtabular}
\end{table*}

\begin{table*}[!htbp]
\continuedfloat
\caption[]{(Continued)}
\begin{ruledtabular}
\begin{tabular}{rlllr}
No. & Observables & Measured & Fitted & Pull\\
\hline
18 & $\mathcal{B}_{\mathrm{non}\!-\!\Xi^0}(\Lambda_c^+\to \Lambda\,K^+\,\pi^0)$ & $(1.29\pm 0.05\pm 0.05\pm 0.06)\times 10^{-3}$~\cite{Belle-II:2026min} & $(1.344\pm0.091)\times10^{-3}$ & $+0.58$\\
19 & $\mathcal{B}(\Lambda_c^+\to \Sigma^-\,K^+\,\pi^+)$ & $(3.8\pm 1.2\pm 0.2)\times 10^{-4}$~\cite{BESIII:2023iwu} & $(3.49\pm0.79)\times10^{-4}$ & $-0.26$\\
20 & $\dfrac{\mathcal{B}(\Lambda_c^+\to \Sigma^+\,K^+\,\pi^-)}{\mathcal{B}_{\mathrm{non}\!-\!K_S^0}(\Lambda_c^+\to \Sigma^+\,\pi^+\,\pi^-)}$ & $(4.44\pm 0.52\pm 0.25)\times 10^{-2}$~\cite{BESIII:2023rky} & $(3.59\pm0.30)\times10^{-2}$ & $-1.48$\\
21 & $\mathcal{B}(\Lambda_c^+\to \Sigma^0\,K^+\,\pi^0)$ & $<5.0\times 10^{-4}$~\cite{AblikimMai:2025zyv} & $(4.0\pm1.3)\times10^{-4}$ & $\cdots$\\
22 & $\mathcal{B}(\Lambda_c^+\to \Sigma^0\,K^+\,\pi^0)$ & $<1.8\times 10^{-3}$~\cite{BESIII:2023dvx} & $(0.40\pm0.13)\times10^{-3}$ & $\cdots$\\
23 & $\mathcal{B}(\Lambda_c^+\to \Xi^-\,K^+\,\pi^+)$ & $(7.74\pm 0.76\pm 0.54)\times 10^{-3}$~\cite{BESIII:2023iwu} & $(4.74\pm0.57)\times10^{-3}$ & $-3.22$\\
24 & $\mathcal{B}_{\mathrm{non}\!-\!\Xi^{*0}}(\Lambda_c^+\to \Xi^0\,K^+\,\pi^0)$ & $(7.79\pm 1.46\pm 0.95)\times 10^{-3}$~\cite{BESIII:2023dvx} & $(4.15\pm0.95)\times10^{-3}$ & $-2.09$\\
25 & $\mathcal{B}(\Lambda_c^+\to n\,K^+\,\pi^0)$ & $<7.1\times 10^{-4}$~\cite{BESIII:2023dvx} & $(0.87\pm0.23)\times10^{-4}$ & $\cdots$\\
26 & $\dfrac{\mathcal{B}_{\mathrm{non}\!-\!\Lambda}(\Lambda_c^+\to p\,K^+\,\pi^-)}{\mathcal{B}(\Lambda_c^+\to p\,K^-\,\pi^+)}$ & $(2.35\pm 0.27\pm 0.21)\times 10^{-3}$~\cite{Belle:2015wxn} & $(0.057\pm0.022)\times10^{-3}$ & $-6.70$\\
27 & $\mathcal{B}(\Lambda_c^+\to \Lambda\,\eta\,\pi^+)$ & $(1.94\pm 0.07\pm 0.11)\times 10^{-2}$~\cite{BESIII:2024mbf} & $(1.905\pm0.079)\times10^{-2}$ & $-0.27$\\
28 & $\dfrac{\mathcal{B}(\Lambda_c^+\to \Lambda\,\eta\,\pi^+)}{\mathcal{B}(\Lambda_c^+\to p\,K^-\,\pi^+)}$ & $0.293\pm 0.003\pm 0.014$~\cite{Belle:2020xku} & $0.296\pm0.012$ & $+0.19$\\
29 & $\mathcal{B}(\Lambda_c^+\to \Sigma^-\,\pi^+\,\pi^+)$ & $(1.81\pm 0.17\pm 0.09)\times 10^{-2}$~\cite{BESIII:2017rfd} & $(2.66\pm0.17)\times10^{-2}$ & $+4.44$\\
30 & $\mathcal{B}_{\mathrm{non}\!-\!K_S^0}(\Lambda_c^+\to \Sigma^+\,\pi^+\,\pi^-)$ & $(4.58\pm 0.10\pm 0.10)\times 10^{-2}$~\cite{BESIII:2026qbp} & $(4.54\pm0.11)\times10^{-2}$ & $-0.30$\\
31 & $\dfrac{\mathcal{B}(\Lambda_c^+\to \Sigma^+\,\pi^+\,\pi^-)}{\mathcal{B}(\Lambda_c^+\to p\,K^-\,\pi^+)}$ & $0.719\pm 0.003\pm 0.024$~\cite{Belle:2018gcs} & $0.704\pm0.018$ & $-0.61$\\
32 & $\dfrac{\mathcal{B}(\Lambda_c^+\to \Sigma^+\,\pi^0\,\pi^0)}{\mathcal{B}(\Lambda_c^+\to p\,K^-\,\pi^+)}$ & $0.247\pm 0.006\pm 0.019$~\cite{Belle:2018gcs} & $0.267\pm0.019$ & $+1.00$\\
33 & $\dfrac{\mathcal{B}(\Lambda_c^+\to \Sigma^0\,\eta\,\pi^+)}{\mathcal{B}(\Lambda_c^+\to p\,K^-\,\pi^+)}$ & $0.120\pm 0.006\pm 0.006$~\cite{Belle:2020xku} & $0.1200\pm0.0085$ & $+0.00$\\
34 & $\dfrac{\mathcal{B}(\Lambda_c^+\to \Sigma^0\,\pi^+\,\pi^0)}{\mathcal{B}(\Lambda_c^+\to p\,K^-\,\pi^+)}$ & $0.575\pm 0.005\pm 0.036$~\cite{Belle:2018gcs} & $0.213\pm0.014$ & $-9.96$\\
35 & $\dfrac{\mathcal{B}_{\mathrm{non}\!-\!\Sigma^+}(\Lambda_c^+\to n\,\eta\,\pi^+)}{\mathcal{B}(\Lambda_c^+\to \Lambda\,\eta\,\pi^+)}$ & $0.155\pm 0.031\pm 0.012$~\cite{BESIII:2026mpt} & $0.155\pm0.033$ & $+0.00$\\
36 & $\mathcal{B}_{\mathrm{non}\!-\!\Lambda,\ \mathrm{non}\!-\!\Sigma^+}(\Lambda_c^+\to n\,\pi^+\,\pi^0)$ & $(0.64\pm 0.09\pm 0.02)\times 10^{-2}$~\cite{BESIII:2022xne} & $(0.620\pm0.025)\times10^{-2}$ & $-0.22$\\
37 & $\mathcal{B}_{\mathrm{non}\!-\!K_S^0,\ \mathrm{non}\!-\!\Lambda}(\Lambda_c^+\to p\,\pi^+\,\pi^-)$ & $(0.499\pm 0.016\pm 0.010)\times 10^{-2}$~\cite{BESIII:2026qbp} & $(0.485\pm0.016)\times10^{-2}$ & $-0.74$\\
38 & $\dfrac{\mathcal{B}_{\mathrm{non}\!-\!K_S^0,\ \mathrm{non}\!-\!\Lambda}(\Lambda_c^+\to p\,\pi^+\,\pi^-)}{\mathcal{B}(\Lambda_c^+\to p\,K^-\,\pi^+)}$ & $(6.70\pm 0.48\pm 0.25)\times 10^{-2}$~\cite{BESIII:2016ozn} & $(7.53\pm0.27)\times10^{-2}$ & $+1.53$\\
39 & $\dfrac{\mathcal{B}(\Lambda_c^+\to p\,\pi^+\,\pi^-)}{\mathcal{B}_{\mathrm{non}\!-\!\Lambda,\ \mathrm{non}\!-\!\Sigma^+}(\Lambda_c^+\to n\,\pi^+\,\pi^0)}$ & $0.72\pm 0.11$~\cite{BESIII:2022xne} & $0.783\pm0.040$ & $+0.57$\\
40 & $\dfrac{\mathcal{B}(\Xi_c^+\to p\,K_S^0\,K_S^0)}{\mathcal{B}(\Xi_c^+\to \Xi^-\,\pi^+\,\pi^+)}$ & $(2.5\pm 1.3)\times 10^{-3}$~\cite{ParticleDataGroup:2026mpi} & $(2.6\pm1.3)\times10^{-3}$ & $+0.06$\\
41 & $\mathcal{B}(\Xi_c^+\to \Sigma^+\,K^+\,K^-)$ & $(4.3\pm 2.5)\times 10^{-3}$~\cite{ParticleDataGroup:2026mpi} & $(0.507\pm0.023)\times10^{-3}$ & $-1.52$\\
42 & $\dfrac{\mathcal{B}(\Xi_c^+\to \Sigma^+\,K^-\,\pi^+)}{\mathcal{B}(\Xi_c^+\to \Xi^-\,\pi^+\,\pi^+)}$ & $(2.7\pm 1.2)\times 10^{-2}$~\cite{ParticleDataGroup:2026mpi} & $(3.2\pm1.1)\times10^{-2}$ & $+0.41$\\
43 & $\mathcal{B}(\Xi_c^+\to p\,K^-\,\pi^+)$ & $(1.135\pm 0.002\pm 0.387)\times 10^{-2}$~\cite{LHCb:2020gge} & $(1.36\pm0.10)\times10^{-2}$ & $+0.59$\\
44 & $\dfrac{\mathcal{B}(\Xi_c^+\to p\,K^-\,\pi^+)}{\mathcal{B}(\Xi_c^+\to \Xi^-\,\pi^+\,\pi^+)}$ & $0.16\pm 0.06\pm 0.02$~\cite{Belle:2019bgi} & $0.214\pm0.031$ & $+0.85$\\
45 & $\mathcal{B}(\Xi_c^+\to \Sigma^-\,\pi^+\,\pi^+)$ & $(5.1\pm 3.4)\times 10^{-3}$~\cite{ParticleDataGroup:2026mpi} & $(12.2\pm2.3)\times10^{-3}$ & $+2.07$\\
46 & $\mathcal{B}(\Xi_c^+\to \Sigma^+\,\pi^+\,\pi^-)$ & $(1.4\pm 0.8)\times 10^{-2}$~\cite{ParticleDataGroup:2026mpi} & $(0.97\pm0.15)\times10^{-2}$ & $-0.54$\\
47 & $\mathcal{B}(\Xi_c^+\to \Xi^-\,\pi^+\,\pi^+)$ & $(2.86\pm 1.21\pm 0.38)\times 10^{-2}$~\cite{Belle:2019bgi} & $(6.38\pm0.89)\times10^{-2}$ & $+2.78$\\
48 & $\dfrac{\mathcal{B}(\Xi_c^+\to \Xi^0\,\pi^+\,\pi^0)}{\mathcal{B}(\Xi_c^+\to \Xi^-\,\pi^+\,\pi^+)}$ & $(6.7\pm 3.5)\times 10^{-2}$~\cite{ParticleDataGroup:2026mpi} & $(25.61921\pm0.00041)\times10^{-2}$ & $+5.41$\\
49 & $\mathcal{B}_{\mathrm{non}\!-\!\Omega^-}(\Xi_c^0\to \Lambda\,K^+\,K^-)$ & $(5.15\pm 1.10\pm 0.67\pm 1.43\pm 0.40)\times 10^{-4}$~\cite{Belle:2013ntc,Belle:2018kzz} & $(4.15\pm0.54)\times10^{-4}$ & $-0.51$\\
50 & $\mathcal{B}_{\mathrm{NR}}(\Xi_c^0\to \Xi^0\,K^+\,K^-)$ & $(7.0\pm 0.7\pm 0.4\pm 2.0\pm 0.5)\times 10^{-4}$~\cite{Belle:2020ito,Belle:2018kzz} & $(11.1\pm1.1)\times10^{-4}$ & $+1.83$\\
51 & $\bar\alpha(\Xi_c^0\to \Lambda\,K^-\,\pi^+)$ & $0.042\pm 0.014\pm 0.004$~\cite{Tonani:2022kfj} & $0.042\pm0.015$ & $-0.01$\\
52 & $\mathcal{B}(\Xi_c^0\to \Lambda\,K^-\,\pi^+)$ & $(1.47\pm 0.09\pm 0.07\pm 0.41\pm 0.11)\times 10^{-2}$~\cite{Ricaurte:2025ask,Belle:2018kzz} & $(1.47\pm0.44)\times10^{-2}$ & $+0.01$\\
\end{tabular}
\end{ruledtabular}
\end{table*}
\clearpage\twocolumngrid

At the adopted masses, 224 of the 265 channels are open. Table~\ref{tab:app-predictions} lists the branching fractions for 126 channels and the integrated decay asymmetries $\bar\alpha$ for 121 of them at the selected minimum. The $\mathrm{NR}$ entry for $\Xi_c^0\to\Xi^0 K^+K^-$ gives the rate and asymmetry calculated from the direct amplitude alone. Belle separates this component from $\Xi^0\phi$ in its amplitude analysis~\cite{Belle:2020ito}. The fit uses the same direct-amplitude integral for inclusive and resonance-excluded branching-fraction inputs to a given channel. The quoted uncertainties are propagated from the local covariance at that minimum. In the five channels with a blank $\bar\alpha$ entry, the asymmetry varies along a locally unconstrained parameter direction. The aligned polarimeter component satisfies $\bar\alpha_z=-\bar\alpha$.

\onecolumngrid
\begin{table*}[!htbp]
\caption{\label{tab:app-predictions}
Illustrative output of \CRAFTS{} for branching fractions and integrated decay asymmetries at the selected minimum, with local fit uncertainties. Bracketed labels on channel names apply only to branching fractions and give the exclusions in the absolute or relative measurements of Table~\ref{tab:app-fit-data}. A bare $\mathcal B$ alongside an exclusion identifies an additional inclusive input. A blank entry denotes an asymmetry that varies along a flat direction. Final phenomenological predictions require further physical input.}
\begin{ruledtabular}
\begin{tabular}{lcclcc}
Channel & $10^3\mathcal{B}$ & $\bar\alpha$ & Channel & $10^3\mathcal{B}$ & $\bar\alpha$\\
\hline
$\Lambda_c^+\to \Sigma^+\,K_L^0\,K_L^0$ & $0.29\pm0.14$ & $-0.32\pm0.29$ & $\Lambda_c^+\to p\,K_L^0\,K_L^0$ & $0.250\pm0.018$ & $-0.62\pm0.35$\\
$\Lambda_c^+\to \Sigma^+\,K_L^0\,K_S^0$ & $(2.0\pm7.9)\times10^{-5}$ & $-0.8\pm1.9$ & $\Lambda_c^+\to \Lambda\,K^+\,K_L^0$ & $2.89\pm0.31$ & $0.63\pm0.13$\\
$\Lambda_c^+\to \Sigma^0\,K^+\,K_L^0$ & $0.45\pm0.13$ & $0.39\pm0.12$ & $\Lambda_c^+\to n\,K^+\,K_L^0$ & $0.73\pm0.14$ & $0.927\pm0.063$\\
$\Lambda_c^+\to \Lambda\,K_L^0\,\pi^+$ & $1.55\pm0.26$ & $0.23\pm0.23$ & $\Lambda_c^+\to \Sigma^+\,K_L^0\,\pi^0$ & $0.58\pm0.17$ & $0.685\pm0.061$\\
$\Lambda_c^+\to \Sigma^0\,K_L^0\,\pi^+$ & $0.68\pm0.14$ & $0.758\pm0.090$ & $\Lambda_c^+\to \Xi^0\,K_L^0\,\pi^+$ & $3.37\pm0.57$ & $-0.954\pm0.039$\\
$\Lambda_c^+\to n\,K_L^0\,\pi^+$ & $15.6\pm1.0$ & $0.161\pm0.068$ & \begin{tabular}[t]{@{}l@{}}$\Lambda_c^+\to p\,K_L^0\,\pi^0$\\[-2pt]{\footnotesize $[\mathcal{B}_{\mathrm{non}\!-\!\Sigma^+}]$}\end{tabular} & $19.89\pm0.52$ & $-0.802\pm0.034$\\
$\Lambda_c^+\to \Sigma^+\,K_S^0\,K_S^0$ & $0.29\pm0.15$ & $-0.32\pm0.30$ & $\Lambda_c^+\to p\,K_S^0\,K_S^0$ & $0.250\pm0.018$ & $-0.62\pm0.35$\\
$\Lambda_c^+\to \Lambda\,K^+\,K_S^0$ & $2.64\pm0.30$ & $0.57\pm0.14$ & $\Lambda_c^+\to \Sigma^0\,K^+\,K_S^0$ & $0.48\pm0.15$ & $0.38\pm0.12$\\
$\Lambda_c^+\to n\,K^+\,K_S^0$ & $0.73\pm0.14$ & $0.927\pm0.063$ & $\Lambda_c^+\to \Lambda\,K_S^0\,\pi^+$ & $1.55\pm0.26$ & $0.23\pm0.23$\\
$\Lambda_c^+\to \Sigma^+\,K_S^0\,\pi^0$ & $0.58\pm0.17$ & $0.685\pm0.061$ & $\Lambda_c^+\to \Sigma^0\,K_S^0\,\pi^+$ & $0.68\pm0.14$ & $0.758\pm0.090$\\
$\Lambda_c^+\to \Xi^0\,K_S^0\,\pi^+$ & $3.37\pm0.57$ & $-0.954\pm0.039$ & $\Lambda_c^+\to p\,\eta\,K_S^0$ & $4.63\pm0.29$ & \\
$\Lambda_c^+\to n\,K_S^0\,\pi^+$ & $18.56\pm0.86$ & $-0.038\pm0.069$ & \begin{tabular}[t]{@{}l@{}}$\Lambda_c^+\to p\,K_S^0\,\pi^0$\\[-2pt]{\footnotesize $[\mathcal{B},\,\mathcal{B}_{\mathrm{non}\!-\!\Sigma^+}]$}\end{tabular} & $21.91\pm0.50$ & $-0.900\pm0.022$\\
\begin{tabular}[t]{@{}l@{}}$\Lambda_c^+\to \Sigma^+\,K^+\,K^-$\\[-2pt]{\footnotesize $[\mathcal{B}_{\mathrm{non}\!-\!\phi}]$}\end{tabular} & $0.584\pm0.076$ & $0.914\pm0.047$ & \begin{tabular}[t]{@{}l@{}}$\Lambda_c^+\to p\,K^+\,K^-$\\[-2pt]{\footnotesize $[\mathcal{B}_{\mathrm{non}\!-\!\phi}]$}\end{tabular} & $0.577\pm0.092$ & $-0.953\pm0.011$\\
$\Lambda_c^+\to p\,K^-\,\pi^+$ & $64.4\pm1.2$ & $0.263\pm0.046$ & $\Lambda_c^+\to \Sigma^-\,K^+\,K^+$ & $(1.93\pm0.27)\times10^{-3}$ & $(2\pm160)\times10^{-3}$\\
$\Lambda_c^+\to \Lambda\,\eta\,K^+$ & $0.620\pm0.050$ &  & \begin{tabular}[t]{@{}l@{}}$\Lambda_c^+\to \Lambda\,K^+\,\pi^0$\\[-2pt]{\footnotesize $[\mathcal{B}_{\mathrm{non}\!-\!\Xi^0}]$}\end{tabular} & $1.344\pm0.091$ & $-0.88\pm0.11$\\
$\Lambda_c^+\to \Sigma^-\,K^+\,\pi^+$ & $0.349\pm0.079$ & $-0.960\pm0.017$ & $\Lambda_c^+\to \Sigma^+\,K^+\,\pi^-$ & $1.63\pm0.14$ & $0.361\pm0.079$\\
$\Lambda_c^+\to \Sigma^0\,K^+\,\pi^0$ & $0.40\pm0.13$ & $0.923\pm0.071$ & $\Lambda_c^+\to \Xi^-\,K^+\,\pi^+$ & $4.74\pm0.57$ & $0.82\pm0.11$\\
\begin{tabular}[t]{@{}l@{}}$\Lambda_c^+\to \Xi^0\,K^+\,\pi^0$\\[-2pt]{\footnotesize $[\mathcal{B}_{\mathrm{non}\!-\!\Xi^{*0}}]$}\end{tabular} & $4.15\pm0.95$ & $-0.02\pm0.24$ & $\Lambda_c^+\to n\,K^+\,\pi^0$ & $0.087\pm0.023$ & $0.903\pm0.092$\\
\begin{tabular}[t]{@{}l@{}}$\Lambda_c^+\to p\,K^+\,\pi^-$\\[-2pt]{\footnotesize $[\mathcal{B}_{\mathrm{non}\!-\!\Lambda}]$}\end{tabular} & $(3.7\pm1.4)\times10^{-3}$ & $0.89\pm0.34$ & $\Lambda_c^+\to \Lambda\,\eta\,\pi^+$ & $19.05\pm0.79$ & \\
$\Lambda_c^+\to \Sigma^-\,\pi^+\,\pi^+$ & $26.6\pm1.7$ & $0.34\pm0.12$ & \begin{tabular}[t]{@{}l@{}}$\Lambda_c^+\to \Sigma^+\,\pi^+\,\pi^-$\\[-2pt]{\footnotesize $[\mathcal{B},\,\mathcal{B}_{\mathrm{non}\!-\!K_S^0}]$}\end{tabular} & $45.4\pm1.1$ & $-0.9541\pm0.0095$\\
$\Lambda_c^+\to \Sigma^+\,\pi^0\,\pi^0$ & $17.2\pm1.3$ & $-0.243\pm0.071$ & $\Lambda_c^+\to \Sigma^0\,\eta\,\pi^+$ & $7.73\pm0.56$ & \\
$\Lambda_c^+\to \Sigma^0\,\pi^+\,\pi^0$ & $13.73\pm0.88$ & $0.34\pm0.12$ & \begin{tabular}[t]{@{}l@{}}$\Lambda_c^+\to n\,\eta\,\pi^+$\\[-2pt]{\footnotesize $[\mathcal{B}_{\mathrm{non}\!-\!\Sigma^+}]$}\end{tabular} & $2.95\pm0.65$ & \\
\begin{tabular}[t]{@{}l@{}}$\Lambda_c^+\to n\,\pi^+\,\pi^0$\\[-2pt]{\footnotesize $[\mathcal{B}_{\mathrm{non}\!-\!\Lambda,\ \mathrm{non}\!-\!\Sigma^+}]$}\end{tabular} & $6.20\pm0.25$ & $0.145\pm0.061$ & \begin{tabular}[t]{@{}l@{}}$\Lambda_c^+\to p\,\pi^+\,\pi^-$\\[-2pt]{\footnotesize $[\mathcal{B},\,\mathcal{B}_{\mathrm{non}\!-\!K_S^0,\ \mathrm{non}\!-\!\Lambda}]$}\end{tabular} & $4.85\pm0.16$ & $0.752\pm0.032$\\
$\Lambda_c^+\to p\,\pi^0\,\pi^0$ & $1.41\pm0.12$ & $-0.723\pm0.068$ & $\Xi_c^+\to \Sigma^+\,K_L^0\,K_L^0$ & $0.318\pm0.023$ & $-0.59\pm0.35$\\
$\Xi_c^+\to p\,K_L^0\,K_L^0$ & $0.65\pm0.71$ & $-0.95\pm0.39$ & $\Xi_c^+\to p\,K_L^0\,K_S^0$ & $0.71\pm0.78$ & $-0.95\pm0.43$\\
$\Xi_c^+\to \Lambda\,K^+\,K_L^0$ & $0.60\pm0.14$ & $-0.64\pm0.21$ & $\Xi_c^+\to \Sigma^0\,K^+\,K_L^0$ & $1.40\pm0.21$ & $0.63\pm0.11$\\
$\Xi_c^+\to \Xi^0\,K^+\,K_L^0$ & $2.36\pm0.47$ & $-0.70\pm0.16$ & $\Xi_c^+\to n\,K^+\,K_L^0$ & $0.095\pm0.018$ & $-0.948\pm0.048$\\
$\Xi_c^+\to \Lambda\,K_L^0\,\pi^+$ & $27.5\pm7.9$ & $0.915\pm0.059$ & $\Xi_c^+\to \Sigma^+\,K_L^0\,\pi^0$ & $37.9\pm7.6$ & $0.45\pm0.22$\\
\end{tabular}
\end{ruledtabular}
\end{table*}

\clearpage
\begin{table*}[!htbp]
\continuedfloat
\caption[]{(Continued)}
\begin{ruledtabular}
\begin{tabular}{lcclcc}
Channel & $10^3\mathcal{B}$ & $\bar\alpha$ & Channel & $10^3\mathcal{B}$ & $\bar\alpha$\\
\hline
$\Xi_c^+\to \Sigma^0\,K_L^0\,\pi^+$ & $34.3\pm7.1$ & $0.41\pm0.21$ & $\Xi_c^+\to \Xi^0\,K_L^0\,\pi^+$ & $2.94\pm0.61$ & $0.871\pm0.095$\\
$\Xi_c^+\to n\,K_L^0\,\pi^+$ & $2.97\pm0.56$ & $0.959\pm0.017$ & $\Xi_c^+\to p\,K_L^0\,\pi^0$ & $5.4\pm1.5$ & $0.939\pm0.023$\\
$\Xi_c^+\to \Sigma^+\,K_S^0\,K_S^0$ & $0.318\pm0.023$ & $-0.59\pm0.35$ & $\Xi_c^+\to p\,K_S^0\,K_S^0$ & $0.165\pm0.086$ & $-0.8\pm3.6$\\
$\Xi_c^+\to \Lambda\,K^+\,K_S^0$ & $0.60\pm0.14$ & $-0.64\pm0.21$ & $\Xi_c^+\to \Sigma^0\,K^+\,K_S^0$ & $1.40\pm0.21$ & $0.63\pm0.11$\\
$\Xi_c^+\to \Xi^0\,K^+\,K_S^0$ & $2.46\pm0.48$ & $-0.76\pm0.14$ & $\Xi_c^+\to n\,K^+\,K_S^0$ & $0.095\pm0.018$ & $-0.948\pm0.048$\\
$\Xi_c^+\to \Lambda\,K_S^0\,\pi^+$ & $28.3\pm8.4$ & $0.926\pm0.052$ & $\Xi_c^+\to \Sigma^+\,K_S^0\,\pi^0$ & $40.1\pm7.9$ & $0.29\pm0.26$\\
$\Xi_c^+\to \Sigma^0\,K_S^0\,\pi^+$ & $26.8\pm5.6$ & $0.13\pm0.30$ & $\Xi_c^+\to \Xi^0\,K_S^0\,\pi^+$ & $2.94\pm0.61$ & $0.871\pm0.095$\\
$\Xi_c^+\to n\,K_S^0\,\pi^+$ & $2.97\pm0.56$ & $0.959\pm0.017$ & $\Xi_c^+\to p\,K_S^0\,\pi^0$ & $5.4\pm1.5$ & $0.939\pm0.023$\\
$\Xi_c^+\to \Sigma^+\,K^+\,K^-$ & $0.507\pm0.023$ & $0.938\pm0.014$ & $\Xi_c^+\to p\,K^+\,K^-$ & $0.1673\pm0.0043$ & $-0.934\pm0.014$\\
$\Xi_c^+\to \Sigma^+\,K^-\,\pi^+$ & $2.04\pm0.77$ & $0.89\pm0.33$ & $\Xi_c^+\to p\,K^-\,\pi^+$ & $13.6\pm1.0$ & $0.492\pm0.100$\\
$\Xi_c^+\to \Xi^-\,K^+\,K^+$ & $(2.61\pm0.23)\times10^{-3}$ & $0.61\pm0.18$ & $\Xi_c^+\to \Lambda\,K^+\,\pi^0$ & $0.069\pm0.027$ & $-0.85\pm0.15$\\
$\Xi_c^+\to \Sigma^-\,K^+\,\pi^+$ & $0.136\pm0.022$ & $0.939\pm0.053$ & $\Xi_c^+\to \Sigma^+\,K^+\,\pi^-$ & $0.2951\pm0.0054$ & $0.260\pm0.046$\\
$\Xi_c^+\to \Sigma^0\,K^+\,\pi^0$ & $0.235\pm0.045$ & $0.96233\pm0.00031$ & $\Xi_c^+\to \Xi^-\,K^+\,\pi^+$ & $0.97\pm0.23$ & $-0.9622\pm0.0053$\\
$\Xi_c^+\to \Xi^0\,K^+\,\pi^0$ & $0.46\pm0.26$ & $0.76\pm0.29$ & $\Xi_c^+\to \Lambda\,\pi^+\,\pi^0$ & $2.69\pm0.46$ & $-0.49\pm0.22$\\
$\Xi_c^+\to \Sigma^-\,\pi^+\,\pi^+$ & $12.2\pm2.3$ & $0.963\pm0.014$ & $\Xi_c^+\to \Sigma^+\,\pi^+\,\pi^-$ & $9.7\pm1.5$ & $-0.916\pm0.025$\\
$\Xi_c^+\to \Sigma^+\,\pi^0\,\pi^0$ & $14.5\pm1.4$ & $-0.53\pm0.20$ & $\Xi_c^+\to \Sigma^0\,\pi^+\,\pi^0$ & $0.78\pm0.33$ & $-0.83\pm0.36$\\
$\Xi_c^+\to \Xi^-\,\pi^+\,\pi^+$ & $63.8\pm8.9$ & $(6\pm429)\times10^{-3}$ & $\Xi_c^+\to \Xi^0\,\pi^+\,\pi^0$ & $16.3\pm2.3$ & $(6\pm431)\times10^{-3}$\\
$\Xi_c^+\to p\,\pi^+\,\pi^-$ & $1.23\pm0.10$ & $0.713\pm0.079$ & $\Xi_c^+\to p\,\pi^0\,\pi^0$ & $0.620\pm0.051$ & $0.712\pm0.079$\\
$\Xi_c^0\to \Lambda\,K_L^0\,K_L^0$ & $0.81\pm0.32$ & $-0.78\pm0.22$ & $\Xi_c^0\to \Sigma^0\,K_L^0\,K_L^0$ & $0.159\pm0.065$ & $-0.72\pm0.23$\\
$\Xi_c^0\to \Sigma^+\,K^-\,K_L^0$ & $0.83\pm0.22$ & $-0.68\pm0.18$ & $\Xi_c^0\to \Sigma^-\,K^+\,K_L^0$ & $0.45\pm0.11$ & $0.22\pm0.36$\\
$\Xi_c^0\to \Lambda\,K_L^0\,\pi^0$ & $3.6\pm1.1$ & $-0.76\pm0.22$ & $\Xi_c^0\to \Xi^-\,K_L^0\,\pi^+$ & $1.81\pm0.43$ & $0.17\pm0.29$\\
$\Xi_c^0\to p\,K_L^0\,\pi^-$ & $8.0\pm1.9$ & $-0.90\pm0.12$ & $\Xi_c^0\to \Lambda\,K_S^0\,K_S^0$ & $0.81\pm0.32$ & $-0.78\pm0.22$\\
$\Xi_c^0\to \Sigma^0\,K_S^0\,K_S^0$ & $0.159\pm0.065$ & $-0.72\pm0.23$ & $\Xi_c^0\to \Sigma^+\,K^-\,K_S^0$ & $0.83\pm0.22$ & $-0.68\pm0.18$\\
$\Xi_c^0\to \Sigma^-\,K^+\,K_S^0$ & $0.45\pm0.11$ & $0.22\pm0.36$ & $\Xi_c^0\to \Lambda\,K_S^0\,\pi^0$ & $3.0\pm1.0$ & $-0.45\pm0.40$\\
$\Xi_c^0\to \Xi^-\,K_S^0\,\pi^+$ & $1.81\pm0.43$ & $0.17\pm0.29$ & $\Xi_c^0\to p\,K_S^0\,\pi^-$ & $8.0\pm1.9$ & $-0.90\pm0.12$\\
\begin{tabular}[t]{@{}l@{}}$\Xi_c^0\to \Lambda\,K^+\,K^-$\\[-2pt]{\footnotesize $[\mathcal{B}_{\mathrm{non}\!-\!\Omega^-}]$}\end{tabular} & $0.415\pm0.054$ & $-0.08\pm0.28$ & $\Xi_c^0\to \Sigma^0\,K^+\,K^-$ & $0.77\pm0.18$ & $-0.952\pm0.041$\\
$\Xi_c^0\to (\Xi^0\,K^+\,K^-)_{\mathrm{NR}}$ & $1.11\pm0.11$ & $0.958\pm0.012$ & $\Xi_c^0\to n\,K^+\,K^-$ & $0.237\pm0.022$ & $-0.9604\pm0.0043$\\
$\Xi_c^0\to \Lambda\,K^-\,\pi^+$ & $14.7\pm4.4$ & $0.042\pm0.015$ & $\Xi_c^0\to \Sigma^+\,K^-\,\pi^0$ & $70\pm17$ & $-0.84\pm0.15$\\
$\Xi_c^0\to \Sigma^0\,K^-\,\pi^+$ & $69\pm18$ & $-0.77\pm0.18$ & $\Xi_c^0\to n\,K^-\,\pi^+$ & $10.6\pm1.1$ & $-0.55\pm0.16$\\
$\Xi_c^0\to \Lambda\,K^+\,\pi^-$ & $0.283\pm0.051$ & $-0.68\pm0.18$ & $\Xi_c^0\to \Sigma^-\,K^+\,\pi^0$ & $0.216\pm0.050$ & $0.54\pm0.21$\\
$\Xi_c^0\to \Sigma^0\,K^+\,\pi^-$ & $0.0123\pm0.0073$ & $-0.67\pm0.64$ & $\Xi_c^0\to \Xi^0\,K^+\,\pi^-$ & $3.20\pm0.35$ & $-0.44\pm0.14$\\
$\Xi_c^0\to \Lambda\,\pi^+\,\pi^-$ & $17.9\pm3.0$ & $-0.74\pm0.12$ & $\Xi_c^0\to \Lambda\,\pi^0\,\pi^0$ & $4.33\pm0.94$ & $-0.82\pm0.15$\\
$\Xi_c^0\to \Sigma^0\,\pi^+\,\pi^-$ & $1.01\pm0.66$ & $0.83\pm0.29$ & $\Xi_c^0\to \Xi^-\,\pi^+\,\pi^0$ & $5.34\pm0.75$ & $(6\pm430)\times10^{-3}$\\
$\Xi_c^0\to \Xi^0\,\pi^+\,\pi^-$ & $162\pm17$ & $-0.958\pm0.021$ & $\Xi_c^0\to \Xi^0\,\pi^0\,\pi^0$ & $59.7\pm9.3$ & $-0.803\pm0.091$\\
$\Xi_c^0\to n\,\pi^+\,\pi^-$ & $0.407\pm0.033$ & $0.712\pm0.079$ & $\Xi_c^0\to n\,\pi^0\,\pi^0$ & $0.206\pm0.017$ & $0.711\pm0.079$\\
\end{tabular}
\end{ruledtabular}
\end{table*}

\twocolumngrid

\section{Scalar nonets in flavor amplitudes}
\label{app:scalar-structure}
This appendix illustrates how \CRAFTS{} can use flavor amplitudes to test the constituent assignment of a hadron independently of a fit.
A quark--antiquark pair and a flavor-antisymmetric diquark--antidiquark pair carry different numbers of valence lines but can realize the same scalar nonet~\cite{Jaffe:1976ig,Maiani:2004uc,Cheng:2010vk,Cheng:2022vbw}. The question is whether the additional quark-flow diagrams enlarge the space of physical amplitudes. The first request considers an arbitrary parent, weak operator and final-state multiplicity, with the singlet and octet amplitudes free.
\par\noindent\begin{minipage}{\linewidth}
\begin{lstlisting}[style=craftsdialogue]
For a decay containing one or more scalar nonets, compare the complete \(SU(3)_F\) amplitudes for \(q\bar q\) and \([qq][\bar q\bar q]\). Keep all singlet and octet amplitudes and impose no dynamical constraint. Derive a channel-independent map and its implications for observables.
\end{lstlisting}
\end{minipage}\par

\subsection{Equivalence for an arbitrary decay}

The two-quark scalar $S^i{}_j\sim q^i\bar q_j$ transforms as $\mathbf{3}\otimes\overline{\mathbf{3}}$. In the four-quark tensor $\St^{ij}{}_{kl}\sim[q^i q^j][\bar q_k\bar q_l]$, each bracket denotes an antisymmetric flavor pair. The antisymmetric diquark transforms as $\overline{\mathbf{3}}$ and the antidiquark as $\mathbf{3}$, so their product also forms a nonet~\cite{deSwart:1963pdg,Jaffe:1976ig,Maiani:2004uc}. The map $\boldsymbol{\Phi}$ between the two scalar assignments and its inverse are
\begin{equation}
\begin{aligned}
 &(\boldsymbol{\Phi} S)^{ij}{}_{kl}\equiv\St^{ij}{}_{kl}
    =\varepsilon^{ijn}\varepsilon_{klm}S^m{}_n,\\
 &(\boldsymbol{\Phi}^{-1}\St)^m{}_n
    =\tfrac14\varepsilon_{ijn}\varepsilon^{klm}\St^{ij}{}_{kl}.
 \end{aligned}
\label{eq:scalar-intertwiner}
\end{equation}
For example, $\St^{31}{}_{23}=S^1{}_2$ identifies $[su][\bar d\bar s]$ and $u\bar d$ as the four- and two-quark realizations, respectively, of the same positively charged isovector scalar. Invariance of $\varepsilon$ makes $\boldsymbol{\Phi}$ commute with every flavor transformation. Both scalar assignments therefore carry $\mathbf{8}\oplus\mathbf{1}$, including an independent singlet.

At fixed momenta and for each spin amplitude, the Wigner--Eckart theorem identifies the allowed flavor amplitudes with linear maps that commute with $SU(3)_F$ transformations~\cite{deSwart:1963pdg,Savage:1989qr}. They map the tensor product of the weak-operator and parent representations into that of the daughters. Superscripts $(2)$ and $(4)$ label the two- and four-quark assignments. For $k$ scalar daughters, the corresponding amplitudes satisfy
\begin{equation}
\begin{aligned}
 \mathcal{A}^{(4)}&=(\mathbb{1}\otimes\boldsymbol{\Phi}^{\otimes k})\,\mathcal{A}^{(2)}\\
 \mathcal{A}^{(2)}&=(\mathbb{1}\otimes(\boldsymbol{\Phi}^{-1})^{\otimes k})\,\mathcal{A}^{(4)} .
\end{aligned}
\label{eq:scalar-any-mode}
\end{equation}
Here $\mathbb{1}$ is the identity on the remaining daughters. Evaluating the two maps on corresponding external states gives the same channel amplitude, because the outgoing bra is composed with $\boldsymbol{\Phi}^{-1}$ on each scalar leg. The tensor product of identical maps commutes with permutations of identical scalars, so exchange projection preserves the isomorphism. A scalar in the initial state is treated by composing on the initial leg with the inverse map. The same map applies to each weak operator and partial wave, including operators with a flavor-breaking insertion.

In a quark-flow diagram let $X^{kl}{}_{ij}$ and $Y^k{}_i$ denote the contractions of the parent, weak operator and remaining external fields for a four- and a two-quark scalar, respectively. Here $X^{kl}{}_{ij}$ is antisymmetrized in each index pair. Expanding $\varepsilon^{ijn}\varepsilon_{klm}$ as a determinant of Kronecker deltas $\delta^i_k$ gives the first equality below. The partial and double traces give the inverse substitution for a two-quark scalar.
\begin{equation}
\begin{aligned}
&X^{kl}{}_{ij}\St^{ij}{}_{kl}
    =2X^{ij}{}_{ij}\text{Tr}[S]-4X^{i\ell}{}_{ij}S^j{}_\ell,\\
& \St^{ij}{}_{kj}=\delta^i_k\,\text{Tr}[S]-S^i{}_k,\\
& Y^k{}_i S^i{}_k
    =\tfrac12(\text{Tr}[Y])\,\St^{mn}{}_{mn}
      -Y^k{}_i\St^{ij}{}_{kj}.
\end{aligned}
\label{eq:scalar-traces}
\end{equation}
Equation~\eqref{eq:scalar-traces} also holds for the outgoing dual tensors. Here $\text{Tr}$ is the flavor trace. The double trace $\St^{mn}{}_{mn}=2\text{Tr}[S]$ retains scalar singlet production through the hairpin contraction~\cite{He:2018php,He:2018joe}. Keeping this term gives the inverse on the singlet as well as on the octet. The substitutions act before a charge state is selected. Consequently the two complete sets of quark-flow diagrams span the same space of channel amplitudes, and any two minimal bases are related by one invertible linear transformation for all channels of that decay mode. This equivalence holds for unrestricted reduced matrix elements, before imposing the KPW rule or any other dynamical constraint.

For the light nonet the isovector $a_0(980)$ and strange $K_0^*(700)$ components correspond directly. In the two-quark assignment the isoscalar components $(S^1{}_1+S^2{}_2)/\sqrt2$ and $S^3{}_3$ correspond to $(u\bar u+d\bar d)/\sqrt2$ and $s\bar s$, respectively. Under $\boldsymbol{\Phi}$ the first acquires a hidden $s\bar s$ pair and the second becomes $[ud][\bar u\bar d]$. The mixing angles $\theta_S$ and $\phi_S$ give the physical states in the two- and four-quark assignments, respectively~\cite{Cheng:2010vk,Cheng:2022vbw}
\begin{equation}
\begin{aligned}
 f_0^{(2)}(980) &= \frac{\sin\theta_S}{\sqrt2}(S^1{}_1+S^2{}_2)+\cos\theta_S\,S^3{}_3\\
 f_0^{(2)}(500) &= \frac{\cos\theta_S}{\sqrt2}(S^1{}_1+S^2{}_2)-\sin\theta_S\,S^3{}_3\\
 f_0^{(4)}(980) &= \frac{\cos\phi_S}{\sqrt2}(S^1{}_1+S^2{}_2)+\sin\phi_S\,S^3{}_3\\
 f_0^{(4)}(500) &= -\frac{\sin\phi_S}{\sqrt2}(S^1{}_1+S^2{}_2)+\cos\phi_S\,S^3{}_3 .
 \end{aligned}
\label{eq:scalar-mixing}
\end{equation}
The choice $\phi_S=\pi/2-\theta_S$ identifies $f_0(980)$ in the two descriptions and rephases $f_0(500)$ by $-1$. The same phase convention applies at production and at decay of an intermediate scalar. Let $a^{(2)}=U a^{(4)}$ relate the vectors of independent reduced amplitudes for the two scalar assignments, with $U$ the invertible change of coefficient basis for the chosen mode. For any channel $f$ the Hermitian matrix $\mathbf{G}_f$ of Eq.~\eqref{eq:width} then obeys
\begin{equation}
 \mathbf{G}_f^{(4)}=U^\dagger \mathbf{G}_f^{(2)}U,~~
 (a^{(4)})^\dagger \mathbf{G}_f^{(4)}a^{(4)}=(a^{(2)})^\dagger \mathbf{G}_f^{(2)}a^{(2)} .
\label{eq:scalar-observables}
\end{equation}
The equality holds with any spin or angular weight inserted before integration and preserves interference between terms with different weak phases. With unrestricted singlet and octet amplitudes and no KPW or other dynamical constraint, flavor data alone cannot distinguish the $q\bar q$ and $[qq][\bar q\bar q]$ realizations of a scalar nonet in any decay mode. The change of basis gives the same rates, polarizations and CP asymmetries in every channel and hence the same minimum $\chi^2$ for identical data and physical inputs. A fit may constrain octet--singlet mixing in either convention. Distinguishing the constituent assignments requires additional dynamics, for example different predictions for singlet production~\cite{Cheng:2010vk,Cheng:2022vbw}.

\subsection{\texorpdfstring{\CRAFTS{} analysis of $D\to PS$}{CRAFTS analysis of D to PS}}

Equation~\eqref{eq:scalar-any-mode} establishes that $SU(3)_F$ cannot distinguish the $q\bar q$ and $[qq][\bar q\bar q]$ assignments of a scalar nonet when the singlet and octet reduced amplitudes are unrestricted. We tested this result for $D\to PS$ with the following \CRAFTS{} request.

\begin{lstlisting}[style=craftsdialogue]
Independently run the flavor-amplitude analysis for \(D\to PS\), with \(S\) the light scalar nonet and \(P\) the pseudoscalar nonet. Use the loop-free tree Hamiltonian at exact \(SU(3)_F\) with \(\lambda_b^{(c)}=0\). Generate the diagrams and amplitudes for both scalar assignments. Compare the unrestricted contractions and give the change of basis and one rate relation.
\end{lstlisting}

\CRAFTS{} generates six tree diagrams for the $q\bar q$ scalar and eleven for the $[qq][\bar q\bar q]$ scalar (Figures~\ref{fig:scalar-two} and \ref{fig:scalar-four}). These diagrams contain 12 and 19 ordered contractions, respectively.

\onecolumngrid
\nointerlineskip\vbox{\hsize=\textwidth\linewidth=\hsize\columnwidth=\hsize
\vskip\baselineskip
\begingroup
\centering
\begin{minipage}[t]{.319\linewidth}\centering
\resizebox{\linewidth}{!}{%
%
}\end{minipage}
\captionof{figure}{Tree diagrams for $D\to PS$ with a $q\bar q$ scalar in the \CRAFTS{} convention. The crossed dots mark the two weak currents, and flavor indices distinguish the light-quark lines. The spectator enters a daughter in $\mathcal{T}_1^{(2)},\mathcal{T}_2^{(2)}$. In $\mathcal{T}_3^{(2)}$--$\mathcal{T}_6^{(2)}$ it annihilates and one flavor-singlet pair is created.}
\label{fig:scalar-two}
\par\endgroup
\vskip .8\baselineskip
\begingroup
\centering
\begin{minipage}[t]{.319\linewidth}\centering
\resizebox{\linewidth}{!}{%
%
%
}\end{minipage}%
\hfill%
\makebox[.319\linewidth]{}
\captionof{figure}{Tree diagrams for $D\to PS$ with a $[qq][\bar q\bar q]$ scalar. Each outgoing scalar bracket encloses four valence lines. In $\mathcal{T}_1^{(4)}$--$\mathcal{T}_6^{(4)}$ the spectator survives and one vacuum pair is created. In $\mathcal{T}_7^{(4)}$--$\mathcal{T}_{11}^{(4)}$ the spectator annihilates and two pairs are created. The diagram labels refer to the four-quark assignment.}
\label{fig:scalar-four}
\par\endgroup
}
\clearpage\twocolumngrid

Before imposing the KPW rule, both assignments give five independent amplitudes in $\overline{\mathbf{6}}$ and six in $\mathbf{15}$. Let $F^{(2)}$ and $F^{(4)}$ be the resulting coefficient matrices for the same 67 flavor-basis channels, with the CKM factor removed from each row. Exact reduction gives
\begin{equation}
 \operatorname{rank}F^{(2)}=\operatorname{rank}F^{(4)}
 =\operatorname{rank}\!\begin{pmatrix}F^{(2)}&F^{(4)}\end{pmatrix}=11 .
 \label{eq:scalar-D-ranks}
\end{equation}
The unchanged rank of the combined matrix establishes that the two assignments span the same space of channel amplitudes. In the bases selected by \CRAFTS{}, the matrix $U$ in Eq.~\eqref{eq:scalar-observables} satisfies $F^{(4)}=F^{(2)}U$ and has $\det U=-8$.

For $D^0$ decays to $a_0(980)^+$, both assignments give
\begin{equation}
\begin{aligned}
 \frac{\mathcal{B}(D^0\to\pi^-a_0(980)^+)}{\mathcal{B}(D^0\to K^-a_0(980)^+)}
 &=\frac{\mathsf{q}_{\pi^-}}{\mathsf{q}_{K^-}}
 \left|\frac{\lambda_{sd}^{(c)}}{V_{cs}^*V_{ud}}\right|^2\\
 &=0.0645\pm0.0004 .
\end{aligned}
 \label{eq:scalar-D-ratio}
\end{equation}
Here $\mathsf{q}_{\pi^-}$ and $\mathsf{q}_{K^-}$ are the corresponding recoil momenta in the $D^0$ rest frame, evaluated with $m_{a_0(980)^+}=0.980\,\mathrm{GeV}$ and $m_{D^0}=1.86484\,\mathrm{GeV}$~\cite{ParticleDataGroup:2026mpi}. The uncertainty is obtained by varying the CKM inputs of Table~\ref{tab:app-inputs} separately at fixed masses and combining their shifts in quadrature. It is dominated by $\sin\theta_{12}$. With unrestricted reduced amplitudes, measurements of $D\to PS$ decays alone cannot distinguish the two scalar assignments.

\end{document}